\documentclass[]{aa}  
\usepackage{graphicx}
\usepackage{txfonts}
\usepackage{mathabx}
\usepackage{caption}
\usepackage{subcaption}
\usepackage{natbib}
\usepackage{placeins}
\usepackage{textcmds}
\usepackage{lineno}
\usepackage{amsmath}

\begin{document} 
\newcommand{\ME}{\(\text{M}_\Earth\)}
\newcommand{\ca}{$\sim$}
\newcommand{\MJ}{\(\text{M}_\text{J}\)}
   \title{Potential detection of embedded planets with circumplanetary disks in the near- to mid-infrared, from VLT/ERIS to ELT/METIS}
    \titlerunning{Potential detection of embedded planets with circumplanetary disks in the near- to mid-infrared, from VLT/ERIS to ELT/METIS}
   \author{L. Hildebrandt
          \inst{1}
          ,
          D. Fedele
          \inst{2}
          , and
          S. Wolf
          \inst{1} 
          }
    \authorrunning{L. Hildebrandt et. al.}
\institute{Institute of Theoretical Physics and Astrophysics, University of Kiel, Leibnizstraße 15, 24118 Kiel, Germany\\         \email{lhildebrandt@astrophysik.uni-kiel.de}\label{inst1}  \and
              INAF Osservatorio Astrofisico di Arcetri, L.go Fermi 5, 50126 Firenze, Italy\label{inst2}
             }

  \abstract 
   {
The direct detection of embedded protoplanets in circumstellar disks (CSDs) remains one of the key challenges in planet formation studies. Thermal emission from circumplanetary material has already been observed with current instruments, while upcoming high-resolution infrared instruments will improve observations with hitherto unreached spatial resolution and sensitivity.

   }
   {
We investigate the feasibility to observe embedded, accreting massive protoplanets and their circumplanetary disks (CPDs). The goal is to assess how selected properties of the protoplanetary disk and embedded protoplanet affect the detectability of CPD emission at near- and mid-infrared wavelengths using the recently offered VLT/ERIS and future ELT/METIS instruments.

    }
  {
We conducted radiative transfer simulations of protoplanetary disks harboring accreting protoplanets, considering various planetary, CPD, and CSD masses, multiple planetary orbital separations, and accretion rates. Corresponding flux maps were generated at four wavelengths in three photometric bands (L', M', and N). Synthetic observations were simulated using instrument specifications for VLT/ERIS and ELT/METIS, including the application of an angular differential imaging algorithm to improve signal extraction.

   }
   {
The flux contrast between the CPD and both the surrounding gap and the central star strongly depends on a planet's mass and accretion rate. Increasing the planetary mass consistently enhances detectability across all wavelengths, while the accretion rate most significantly improves contrast in the mid-infrared. In the simulated observations with ERIS, we recover a detectable planetary signal in most considered cases at shorter orbital separations. The simulated METIS observations performed well in the L' band, with most reconstructed planetary flux contrasts closer to the ideal ones than those reconstructed from simulated ERIS observations. Simulated observations of low-mass planets produce only faint residuals, which hinder an accurate reconstruction of contrast values, particularly in the N bands. While only slightly improving the absolute contrast values, larger orbital separations facilitate the ADI process, boosting both the accuracy and the likelihood of successfully reconstructing the planetary flux signal.

    }
   {The mid-infrared instruments ERIS and METIS enable a detection of accreting protoplanets embedded in CSDs for all simulated planets with masses of 1 \MJ \,\,and orbital radii $\geq50$ au. The detection of lower-mass planets (0.25 and 0.5 \MJ) is generally possible at accretion rates of $2\cdot10^{-6}$ \MJ \,yr$^{-1}$, while lower accretion rates further require a lower CSD mass of $10^{-3} \,\, \rm M_\odot$ for a possible detection. The contrast between the CPD and its surrounding environment is highly wavelength-dependent, with the L' and M' bands offering improved planet-to-gap contrast, while an advantageous planet-to-star contrast exists in the N band. In most cases the simulated ERIS observations give flux contrasts close to the ideal values, whereas the simulated METIS observations improve the accuracy of the estimated contrast values and extend the range of possible observations into the N band. These findings support the use of combined multiwavelength observations for maximizing the potential of detecting massive planet formation and characterizing their circumplanetary environments.}

   \maketitle
   \nolinenumbers

\section{Introduction}\label{sec:introduction}

The study of protoplanetary disks and the detection of embedded protoplanets have significantly advanced our understanding of planet formation and evolution.
High-contrast imaging techniques have been pivotal in these advancements, with instruments such as the Spectro-Polarimetric High-contrast Exoplanet REsearch (SPHERE) on the Very Large Telescope \citep[VLT;][]{beuzit2019A&A...631A.155B} providing unprecedented views of these complex systems. 
SPHERE has successfully imaged numerous protoplanetary disks, revealing detailed structures such as gaps, rings, and spirals that are often attributed to the presence of embedded protoplanets \citep[see, e.g.,][]{benisty2023ASPC..534..605B, muro-arena2020A&A...635A.121M, ren2020ApJ...898L..38R}. 
However, while SPHERE has provided valuable results, its observations are limited to radiation at optical to near-infrared wavelengths, which, besides the potentially heavily attenuated direct radiation of the embedded protoplanet, is predominantly affected by scattering from small dust particles in the disk.

Direct observations of protoplanets are important for testing and refining theoretical models of planet formation. While features such as gaps and spirals in protoplanetary disks strongly suggest the presence of forming planets, unambiguous detections provide the necessary link between disk structures and embedded objects. 
Kinematic detections of a planet in a gap have been reported within the disks of, for example, HD 97048 \citep{pinte2019NatAs...3.1109P} and AS209 \citep{bae2022ApJ...934L..20B, fedele2023A&A...672A.125F}, providing strong evidence for the planet-driven origin of such features.
The PDS 70 system serves as a well-studied example, where two embedded protoplanets have been detected inside a wide disk gap, establishing a direct correspondence between disk morphology and young planets \citep{keppler2018A&A...617A..44K}. More recently, \citet{van_Capelleveen_2025} announced the first unambiguous detection of an embedded ring-shaping planet in a young solar analog. Moreover, \citet{maio2025A&A...699L..10M} report the detection of an embedded protoplanet candidate, located at the end of a spiral structure in the HD\,135344B disk, while \citet{stolker2025A&A...700A..21S} observe a close-in young giant planet around HD\,135344A. These studies reinforce the relationship between disk structures and the presence of newly formed planets. Additionally, \citet{hammond2023MNRAS.522L..51H} confirm Keplerian motion of a gap-carving protoplanet in the HD 169142 disk, further substantiating this link by tracking the movement of a planetary candidate together with its spiral wake. These studies, among others, provide compelling observational support for the scenario in which substructures in protoplanetary disks are signatures of ongoing planet formation and can, in rare cases, be directly associated with the presence of embedded protoplanets.

\citet[henceforth abbreviated as KW22]{krieger2022A&A...662A..99K} demonstrate that low-mass giant planets embedded in protoplanetary disk gaps can be directly detected under specific conditions using high-contrast visible-to-near-infrared (VIS/NIR) imaging, with detectability strongly dependent on planetary mass, accretion rate, and circumplanetary disk (CPD) properties. Their simulations reveal that multiwavelength observations are essential for optimizing detection and characterization, while also providing constraints on system parameters even in cases of non-detection. Additionally, \citet{zhu2015ApJ...799...16Z} provide theoretical spectral energy distributions (SEDs) of accreting CPDs, showing that their emission can dominate over the planet itself at near- to mid-infrared wavelengths, with flatter SED slopes in the L’, M, and N bands enabling distinction from planetary or stellar sources. Building on the work of KW22 for SPHERE observations in the VIS/NIR and \citet{zhu2015ApJ...799...16Z} on mid-infrared signatures of accreting CPDs, this study aims to analyze the impact of various planetary and disk parameters on the contrast and observability of protoplanets using simulated observations for the Enhanced Resolution Imager and Spectrograph (ERIS; \citealt{davies2023A&A...674A.207D}), and the Mid-infrared ELT Imager and Spectrograph (METIS; \citealt{brandl2021Msngr.182...22B}). 
With its NIX imager, ERIS operates at the near-infrared J band at 1\,$\mu$m up to the mid-infrared M band at 5\,$\mu$m. It offers enhanced sensitivity, with an angular resolution of 13 mas, which can complement and extend the findings of SPHERE. 
METIS, on the other hand, operates across the entire mid-infrared between 3 and 13 $\mu\text{m}$, with an angular resolution of 5.5 mas to 6.8 mas, which enables tracing deeper disk layers and reduces scattering effects, thus offering a more comprehensive view of the thermal emission from both the protoplanet and the disk.

Numerous studies have employed radiative transfer simulations to model protoplanetary disks and generate synthetic observations, enabling comparisons with real data from instruments such as ALMA, SPHERE, and JWST. These simulations have been essential in interpreting disk substructures, such as gaps, rings, and spirals, and in predicting the observational signatures of embedded protoplanets \citep[see, e.g.,][]{wolf2005ApJ...619.1114W, ruge2016A&A...590A..17R, ober2015A&A...579A.105O, szulagyi2021MNRAS.506...73S, chen2022MNRAS.516..506C}.
By simulating observations with ERIS and METIS, this study seeks to evaluate how different planetary and disk parameters influence the near- and mid-infrared flux contrasts between the gap, the CPD, and the star. 
This approach bridges the gap between existing observational constraints and the future potential of ELT-era instrumentation and demonstrates how the complementary capabilities of ERIS and METIS can improve upon existing results, ultimately advancing our knowledge of protoplanetary systems and planet formation. 

In Sect. \ref{sec:methods}, we present the radiative transfer code used to simulate the flux maps, with the disk and planet model setup and the simulation grid.
Section \ref{sec:results} focuses on the temperature distributions, the subsequently simulated flux maps, and the simulated ERIS and METIS observations.
The parameter impact on the flux contrasts and observability of the simulated protoplanets is discussed in Sect. \ref{sec:discussion}, before a summary of the results is given in Sect. \ref{sec:conclusion}.

\section{Setup and methods}\label{sec:methods}
In the following section we describe the general structure of the modeled systems in this study and the considered parameter space for the simulated protoplanetary systems.
We further give a brief explanation of the Monte Carlo radiative transfer (MCRT) simulations performed for this.

\subsection{Model setup}\label{sec:setup}
This work considers the case of a young star with a surrounding  circumstellar disk (CSD), with an embedded protoplanet with its own CPD embedded inside a gap in the CSD.
Both the CSD and CPD were constructed as analytical density distributions, based on a model established by \citet{lyndenbell1974MNRAS.168..603L} and \citet{hartmann1998ApJ...495..385H}.
The exact parameters of these density distribution models were set individually by empirically determined values for the star \citep[see, e.g.,][]{andrews2009ApJ...700.1502A, galli2015A&A...580A..26G} and based on hydrodynamic simulations for the planet \citep[see, e.g.,][]{tanigawa2012epsc.conf..610T, szulagyi2017ApJ...842..103S, ayliffe2009MNRAS.397..657A}.
To model the gap caused by the accreting protoplanet, we modified the CSD density distribution by a gap profile model, based on an empirically determined model from \citet{kanagawa2016PASJ...68...43K, kanagawa2017PASJ...69...97K}, which was further modified by \citet{yun2019ApJ...884..142G}.
The model setup in this work is consistent with that of KW22, where a detailed explanation of the disk and gap setup, the modeled protoplanets, and the dust model can be found.

For the parameter study in this work, we varied a number of planetary, CPD, and CSD parameters, an overview of which can be found in Table \ref{tab:parameters}.
The total mass of the CSD ($M_{\text{CSD}}$) varies within a range consistent with observational constraints for disks around T Tauri stars \citep[see, e.g.,][]{andrews2009ApJ...700.1502A, galli2015A&A...580A..26G}, which enables a comparison with both high- and low-mass disk regimes.
The planetary mass ($M_{\rm p }$) was varied between 0.25 $\text{M}_\text{J}$ and 1 $\text{M}_\text{J}$, and the mass accretion rate ($\dot M_{\rm p }$) was sampled at both a typically low and a high value, as estimated by \citet{tanigawa2016ApJ...823...48T}.
The total mass of the CPD ($M_{\text{CPD}}$) is a varied parameter, based on estimates by \citet{szulagyi2017ApJ...842..103S} for a Jupiter-mass planet. 
These parameter values are also consistent with KW22, where the reasoning in the choice of the exact numbers is further explained.
Unlike KW22, we varied the orbital separation of the planet between 25, 50, and 100 au, since two of the other considered planetary separations of KW22 fall inside ERIS's coronagraph.
The unique combinations of these parameters yield 72 distinct density distributions. 
An overview of the individual parameter combinations and simulation indices is provided in Appendix \ref{app:param_overview}. For each of these 72 distributions, radiative transfer simulations were performed at four wavelengths, resulting in a total of 288 flux maps.
To study the effect of the disk inclination, we further created flux maps for inclinations of 0, 10, 20, 30, 45, and 60 degrees.

\begin{table}[]
    \caption{Collection of the selected model parameters.}
    \begin{tabular}{l|l l}
         \hline
         
         Parameter & Variable & Value(s) \\
         \hline
         \hline
         &&\\
         \textit{Star:}&&\\
         Luminosity & $L_* (\text{L}_\odot) $ & 0.7\\
         Temperature & $T_* (\text{K})$ & 3800\\
         Mass & $M_* (\text{M}_\odot)$ & 0.5\\
         Distance & $d (\text{pc})$ &140\\
       
         &&\\
         \textit{Circumstellar disk:}&&\\
         Inner radius & $r_{\text{in;s}}$& Sublimation\\
         Outer radius & $r_{\text{out;s}}(\text{au})$& 300\\
         \textbf{Total mass}&$M_{\text{CSD}} (10^{-2} \,\, \text{M}_\odot) $& $0.1$, $1$\\
         
         &&\\
         \textit{Planet:}&&\\
         \textbf{Mass}& $M_{\rm p }  (\text{M}_\text{J})$ & 0.25, 0.5, 1 \\
         \textbf{Mass accretion rate}& $ \dot M_{\rm p } ( 10^{-6} \,\,\text{M}_\text{J} \,\text{yr}^{-1})$ & $0.4$, $2 $\\
         Radius &  $R_{\rm p } (\text{R}_\text{J}) $ & 1\\
         \textbf{Radial position} & $r_{\rm p } (\text{au})$&25, 50, 100 \\

         &&\\
         \textit{Circumplanetary disk:}&&\\
         Inner radius & $r_{\text{in};p} $& Sublimation\\
         Outer radius & $r_{\text{out};p}(R_{\text{Hill}})$& 0.6\\
         \textbf{Total mass}&$M_{\text{CPD}} (10^{-3}  \,\,\text{M}_\text{J}) $& $ 0.1$, $1$\\
    \end{tabular}
    \label{tab:parameters}
\end{table}

\subsection{Radiative transfer simulations}\label{sec:mcrt}
The MCRT simulations in this study were performed using Mol3D \citep{ober2015A&A...579A.105O}. 
Given a dust density distribution and a list of radiation sources, Mol3D traces the paths and interactions (e.g., scattering, absorption, and reemission) of individual photon packages as they propagate through the model space. 
The spherical model space is centered on the star and consists of grid cells with constant physical properties in each cell.
To enhance the detail of the radiative transfer simulations in the vicinity of the planet, we created a high-resolution region at the position of the planet and set a lower resolution for the remainder of the disk.
The high-resolution region consists of 61 cells in each coordinate direction~$(r, \phi, \theta)$, centered on the planet and extends radially to~0.6~times Hill radius of the planet. Because the Hill radius depends on the planet mass, the size of the high-resolution region varies between model cases.
Beyond this high-resolution region, we considered 174 cells in $\phi$ and 172 cells in $\theta$ direction, each with constant cell widths.
For the $r$ direction, we used logarithmic sampling of cell borders, with the cell width increasing from the sublimation-limited inner disk radius out to 300~au from the star.
Due to the variable size of the high-resolution region, the total number of cells in the $r$ direction varies between 319 and 344 cells across the simulations.

\section{Results}\label{sec:results}
This section focuses on the simulated flux maps of the modeled protoplanetary systems and the subsequent simulated observations thereof.
First, we give a brief description of the temperature distributions used in this study, which are based on KW22.
We then present the resulting synthetic flux maps, obtained from applying the aforementioned MCRT code to the existing temperature distributions for the additional wavelengths in the MIR range.
Based on these synthetic flux maps, we then discuss instrument-specific synthetic observations, assuming the ERIS and METIS instruments, which we analyze for parameter constraints and potential observability.

\subsection{Temperature distributions}\label{sec:dust_temp}
\begin{figure*}
    \centering
    \sidecaption
  \includegraphics[width=12cm]{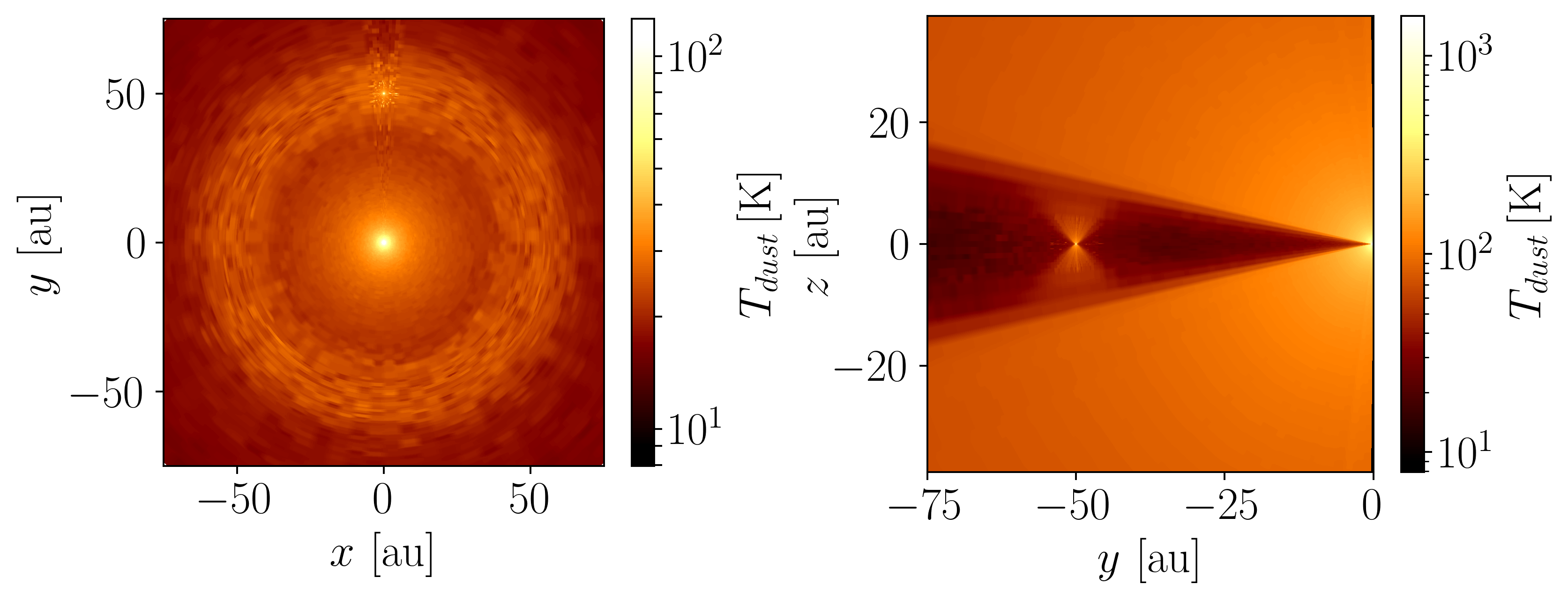}
    \caption{Temperature distribution of the model with \( M_{\rm p } = 1\,\text{M}_\text{J} \),\(r_{\rm p } = 50 \,\text{au}\), \( \dot{M}_{\rm p } = 2 \times 10^{-6}\,\text{M}_\text{J}\,\mathrm{yr}^{-1} \), \( M_{\text{CPD}} = 10^{-3}\,\text{M}_\text{J} \), and \( M_{\text{CSD}} = 10^{-3}\,\text{M}_\odot \). Left: Midplane temperature distribution. Right: Vertical cut through the disk temperature profile at the position of the planet.}
    \label{fig:T_dust}
\end{figure*}

This study builds on the work of KW22 and uses the same dust and temperature distributions.
The temperature distribution for each model was computed using a two-step approach, in which the star emits \( 10^8 \) photon packages that affect the temperature distribution of the entire disk, while the planet emits \( 10^7 \) photon packages, primarily influencing the region in its immediate vicinity.
An example of a resulting temperature distribution is shown in Fig.~\ref{fig:T_dust}. 
The figure displays the temperature distribution in both the midplane (left) and along a vertical slice through the position of the planet (right). 
In the midplane, the regions near the star and the planet appear as bright, high-temperature zones, with a localized temperature increase also visible at the location of the disk gap. 
The vertical slice reveals the shadowing effect of the CPD on the hot region surrounding the planet.

\subsection{Ideal flux maps}\label{sec:flux_maps}
\begin{figure*}
    \centering
    \includegraphics[width=0.95\linewidth]{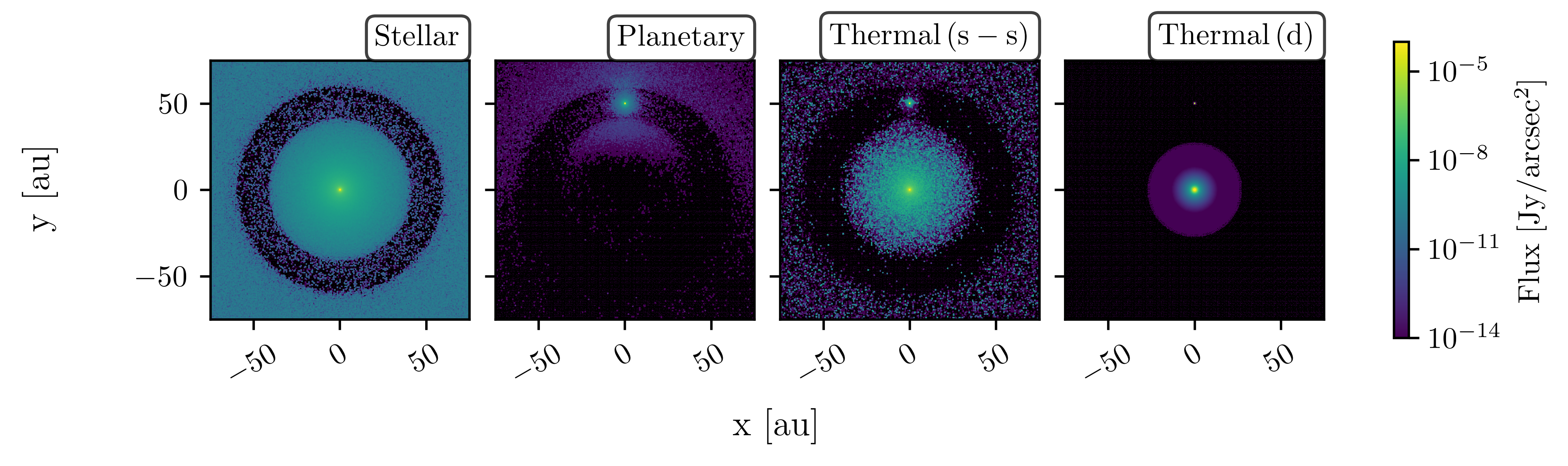}
    \caption{Overview of the different radiation sources for the simulated flux maps of the model with \(M_{\rm p } = 1 \,\text{M}_\text{J}, \,\,r_{\rm p } = 50 \,\text{au},\,\,\dot M_{\rm p } = 2\cdot 10^{-6}\, \text{M}_\text{J} \,\,\text{yr}^{-1}, \,\,M_{\text{CPD}} = 10^{-3}\, \text{M}_\text{J}, \,\, \text{and} \,\, M_{\text{CSD}} = 10^{-3} \,\text{M}_\odot\) for the N band at $10.75 \mu\mathrm{m}$. From left to right: Stellar radiation, planetary radiation, self-scattered dust emission, and unscattered dust emission.}
    \label{fig:fluxmap_source_parts}
\end{figure*}

To assess the feasibility of detecting the embedded protoplanet as a function of selected parameter settings, we simulated monochromatic flux maps for all parameter combinations at wavelengths corresponding to the L’ ($ 3.58\,\mu\mathrm{m} $; ERIS \& METIS), M’ ($4.73\,\mu\mathrm{m} $; METIS), and N bands (N1: $8.01 \mu\mathrm{m}$, N2: $10.75 \mu\mathrm{m}$; METIS).
Each flux map combines four radiation components, simulated separately and shown for an exemplary case in Fig.~\ref{fig:fluxmap_source_parts}: direct/scattered stellar radiation ($10^7$ photon packages, left), direct/scattered planetary radiation ($10^6$, second from the left), self-scattered dust emission (second from the right), and unscattered dust radiation ($10^8$ photon packages, right). For this simulated N2 band flux map, the dominant radiation component is the unscattered dust radiation, while the planetary radiation only shows a weak trace in its flux map. The relative impact of each radiation source on the total flux map strongly depends on the specific wavelength, where in the L' band case, for example, the stellar radiation component becomes the dominant component.

\begin{figure*}
    \centering
    \includegraphics[width=0.95\linewidth]{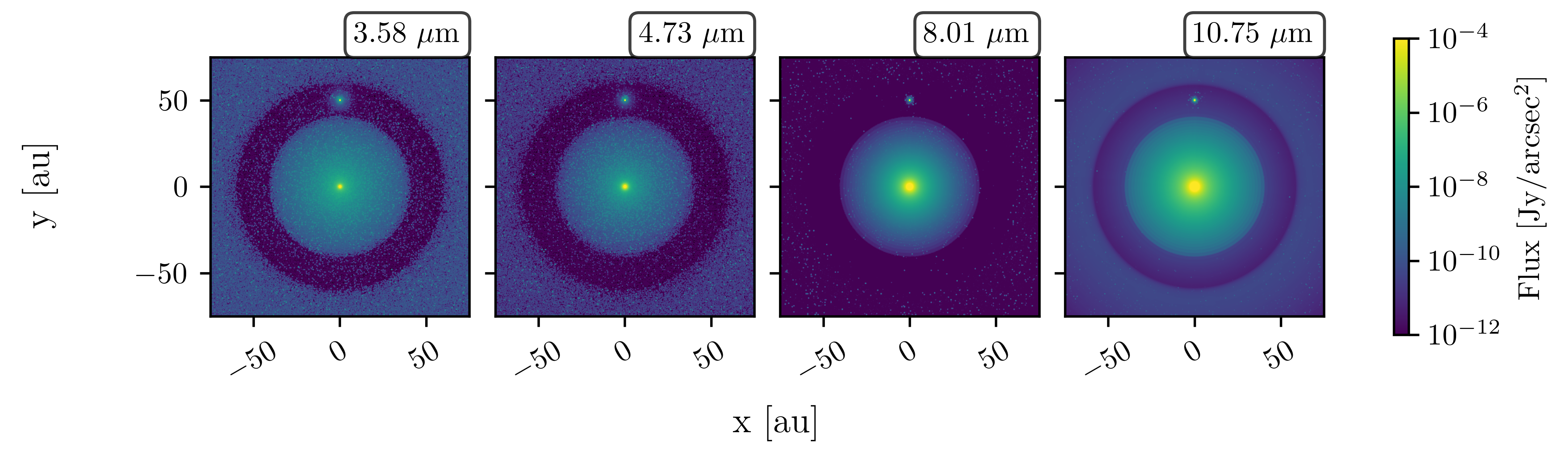}
    \caption{Simulated monochromatic flux maps of the model with \(M_{\rm p } = 1 \,\text{M}_\text{J}, \,\,r_{\rm p } = 50 \,\text{au},\,\, \dot M_{\rm p } = 2\cdot 10^{-6}\, \text{M}_\text{J} \,\,\text{yr}^{-1}, \,\,M_{\text{CPD}} = 10^{-3}\, \text{M}_\text{J}, \,\, \text{and} \,\, M_{\text{CSD}} = 10^{-3} \,\text{M}_\odot\) for the L', M', N1, and N2 bands (left to right).}
    \label{fig:fluxmap_wl_mult}
\end{figure*}

\begin{figure}
    \centering
    \includegraphics[width=0.95\linewidth]{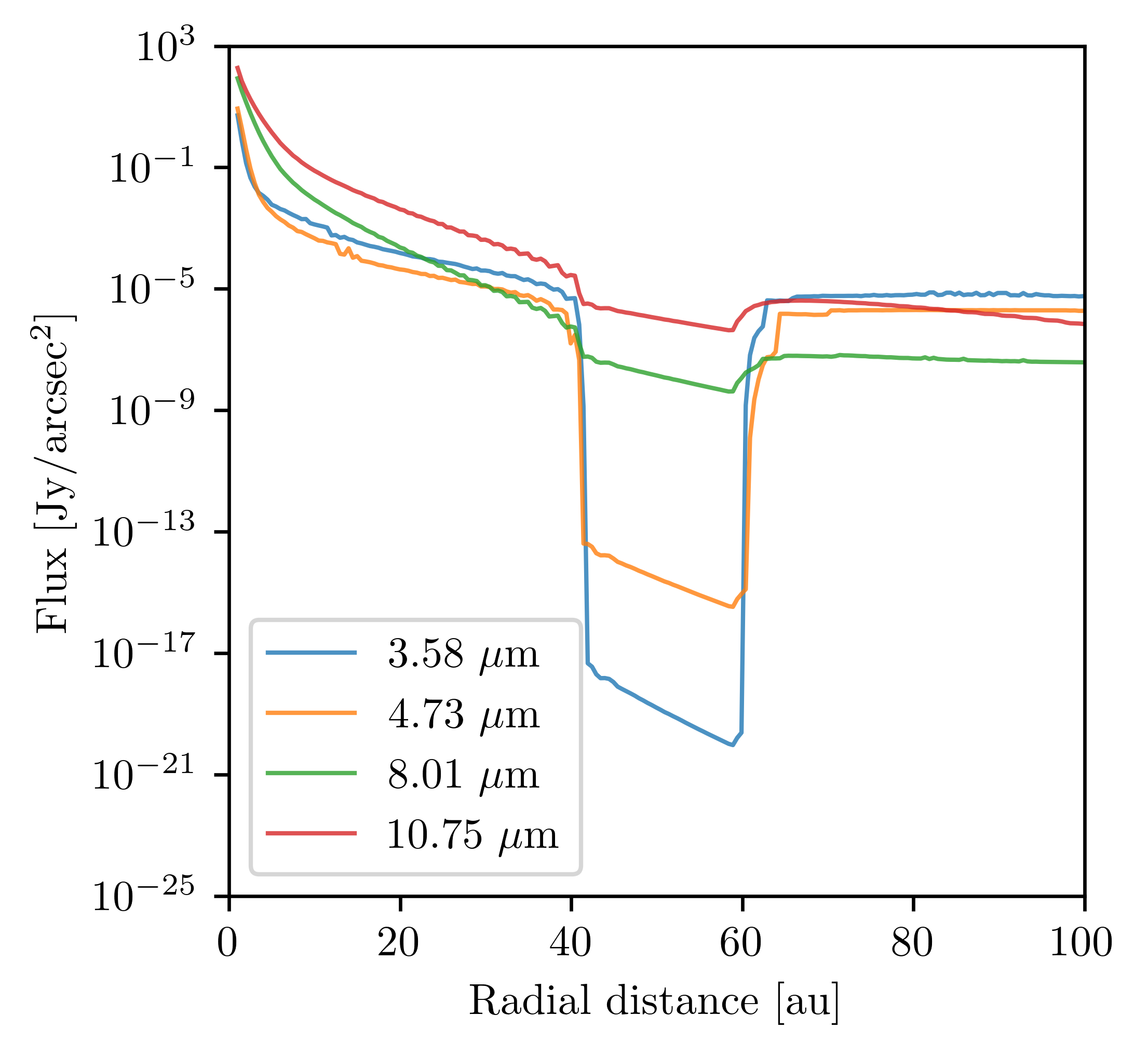}
    \caption{Radial brightness profiles of the model with \( M_{\rm p } = 1\,\text{M}_\text{J} \),  \(r_{\rm p } = 50 \,\text{au}\), \,\,\( \dot{M}_{\rm p } = 2 \times 10^{-6}\,\text{M}_\text{J}\,\mathrm{yr}^{-1} \), \( M_{\text{CPD}} = 10^{-3}\,\text{M}_\text{J} \), and \( M_{\text{CSD}} = 10^{-3}\,\text{M}_\odot \) for multiple wavelengths.}
    \label{fig:crosssec}
\end{figure}

Figure~\ref{fig:fluxmap_wl_mult} presents flux maps at all four wavelengths, each showing the central star, a radially symmetric gap (dark ring), and the planet with its bright CPD embedded within the gap. Both the CSD and CPD display radially decreasing flux profiles. The flux levels and CPD brightness relative to the star and the gap vary strongly with wavelength, as does the local brightness decrease inside the gap. As shown in the radial cross sections for all bands in Fig.~\ref{fig:crosssec}, the gap brightness ranges from a local decrease of 14 orders of magnitude in the L$^{\prime}$ band to 1 order of magnitude in the N band.

\subsection{Simulated observations}\label{sec:sim_obs}
In this section, we detail the generation of simulated observations from ideal flux maps for the ERIS and METIS instruments. To simulate observations of ERIS's NIX imager, we convolved the flux maps with an empirically derived point spread function (PSF) and added noise estimated from archival data. METIS simulations were performed using the ScopeSim Python package \citep{leschinski2020SPIE11452E..1ZL}.
It should be noted that at this point only ERIS exists as an observing instrument, with already measured noise levels and PSFs, while the METIS simulations are based on defined specifications.

For both instruments we employed angular differential imaging (ADI) to simulate a 30-minute observation. We rotated the flux maps around their central pixel—mimicking field-of-view rotation during observation—using 31 evenly spaced angular steps. The simulated disks were placed at the celestial coordinates of HD\,169142 \citep[motivated by its notably observed disk structures; see, e.g.,][]{gratton2019A&A...623A.140G}, assuming observations between 15 minutes before and after zenith. The maximum field rotation angles at the ERIS (VLT, Cerro Paranal) and METIS (ELT, Cerro Armazones) sites were 36.22° and 36.15°, respectively, yielding negligible pixel shifts between instruments. Due to the observed inclination of HD\,169142 of 13 degrees \citep{Raman_2006}, we selected the simulated flux maps with an inclination of 10 degrees to further increase the accuracy of the simulated observations.

After the rotation, we resized the flux maps to match instrument-specific pixel scales and numbers (see Table~\ref{tab:map_sizes}). For ERIS, we convolved the maps with one of eight randomly selected archival PSFs to emulate PSF instability, applied a coronagraph transmission curve, and added Gaussian noise based on archival HD135550 observations. For our METIS simulations, we used ScopeSim, selecting the appropriate imager for each wavelength and setting the observation time to one minute per step.

Example ERIS and METIS simulations can be seen in Fig. \ref{fig:sim_observations} and correspond to model parameters \(M_{\rm p } = 1\,\text{M}_\text{J}\),\(r_{\rm p } = 50 \,\text{au}\),  \(\dot{M}_{\rm p } = 2 \times 10^{-6}\,\text{M}_\text{J}\,\mathrm{yr}^{-1}\), \(M_{\text{CPD}} = 10^{-3}\,\text{M}_\text{J}\), and \(M_{\text{CSD}} = 10^{-2}\,\text{M}_\odot\). We computed a pixel-wise median image across all rotation angles, while masking the pixels at the calculated position of the planet to prevent self-subtraction of the planetary flux. We then subtracted the median image from each rotated map to generate residuals, and derotated these residuals to align them. The final residual image was obtained via a pixel-wise median of the derotated residuals, as illustrated in Fig. \ref{fig:adi_results} for the aforementioned model. 

\begin{table}[]
    \centering
    \caption{Instrument- and wavelength-band-dependent pixel sizes and pixel counts of the simulated flux maps.} 
    \begin{tabular}{c|c c c }
        Instrument & Wavelength band & Pixel  & Image\\
         & & size [mas] &  size [Pixel] \\
        \hline\\
        Ideal map & $\rm L^\prime$ , $\rm M^\prime$, N1, N2 & 3.5 & 1201 $\times$ 1201\\
        \\
         ERIS & $\rm L^\prime$ & 13 & 331 $\times$331 \\
         METIS & $\rm L^\prime$, $\rm M^\prime$ & 5.5 & 765$\times$765\\
         METIS & N1, N2 & 6.8 & 617$\times$617\\
    \end{tabular}
    
    \label{tab:map_sizes}
\end{table}

\begin{figure*}
\sidecaption
\addtocounter{figure}{-1}
      \begin{subfigure}[t]{6cm}
        \centering
        \includegraphics[width=0.95 \textwidth]{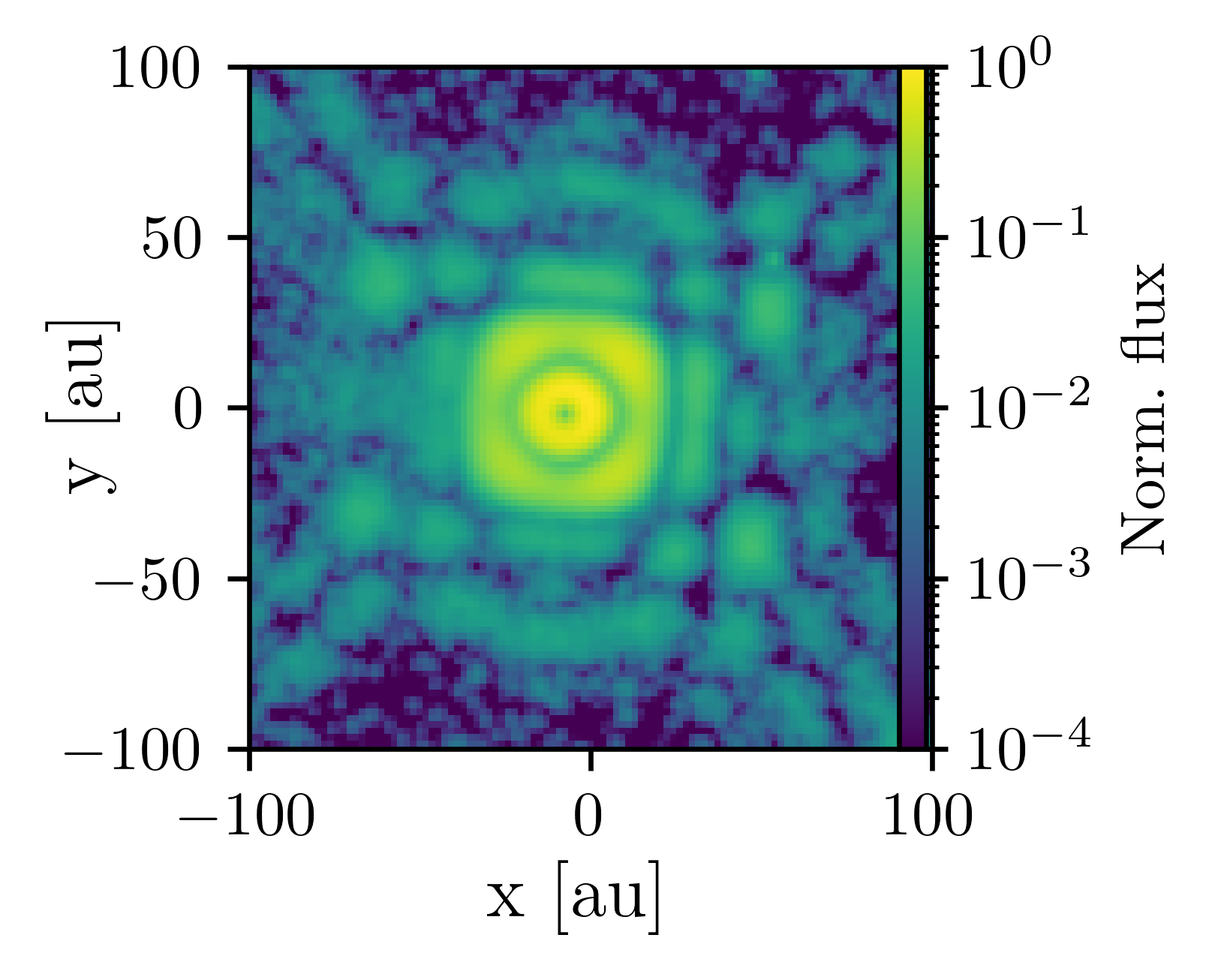}
    \end{subfigure}    
    \begin{subfigure}[t]{6cm}
        \centering
        \includegraphics[width=0.95 \textwidth]{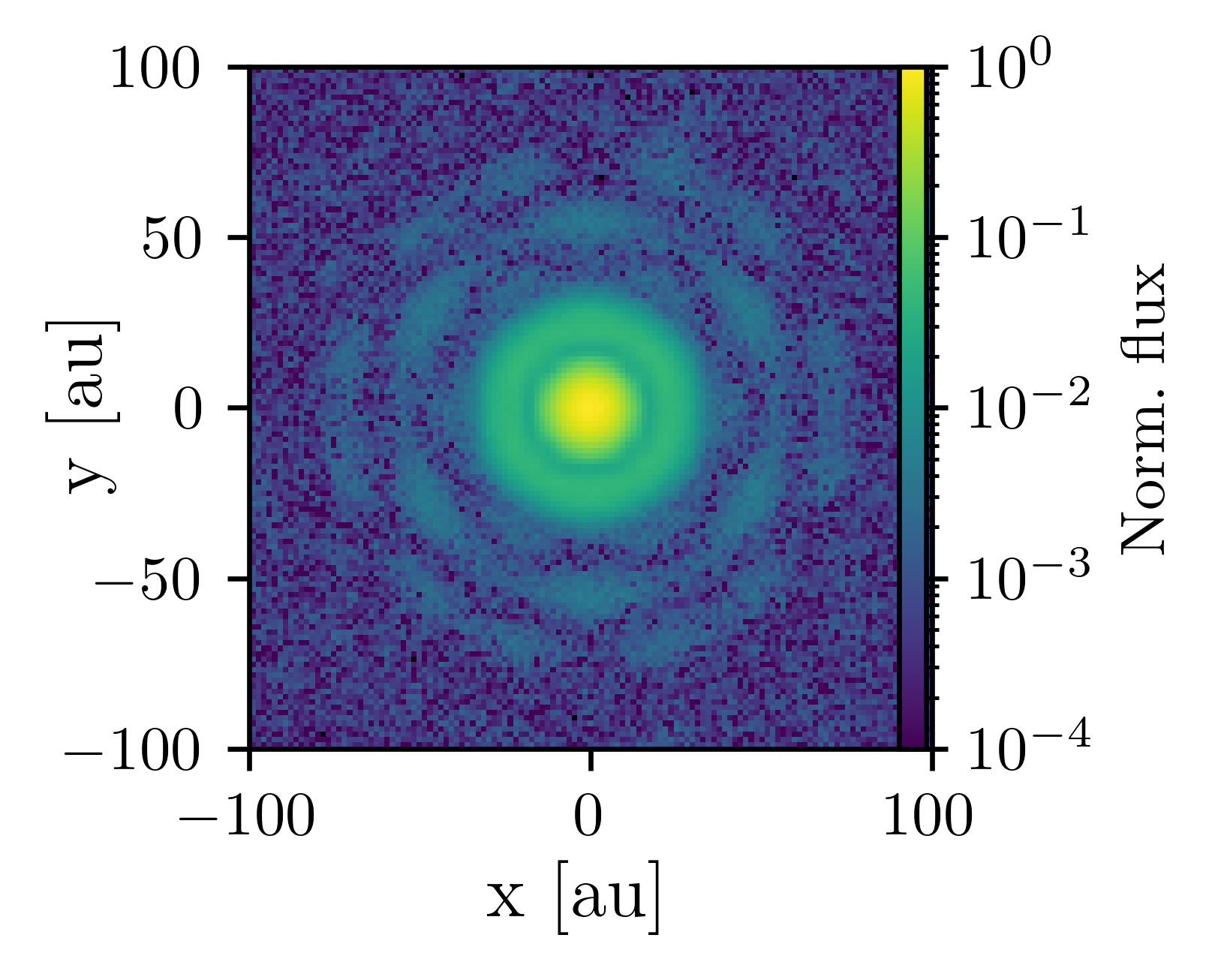}
    \end{subfigure}
   \caption{Simulated observations for the model with \(M_{\rm p } = 1 \,\text{M}_\text{J}, \,\,r_{\rm p } = 50 \,\text{au},\,\,\dot M_{\rm p } = 2\cdot 10^{-6}\, \text{M}_\text{J} \,\,\text{yr}^{-1}, \,\,M_{\text{CPD}} = 10^{-3}\, \text{M}_\text{J}, \,\, \text{and} \,\, M_{\text{CSD}} = 10^{-2} \,\text{M}_\odot\) in the L' band for ERIS (left) and in the N2 band for METIS (right).}
    \label{fig:sim_observations}
\end{figure*}

\begin{figure*}
\sidecaption
\addtocounter{figure}{-1}
     \begin{subfigure}[t]{6cm}
        \centering
        \includegraphics[width=0.95 \textwidth]{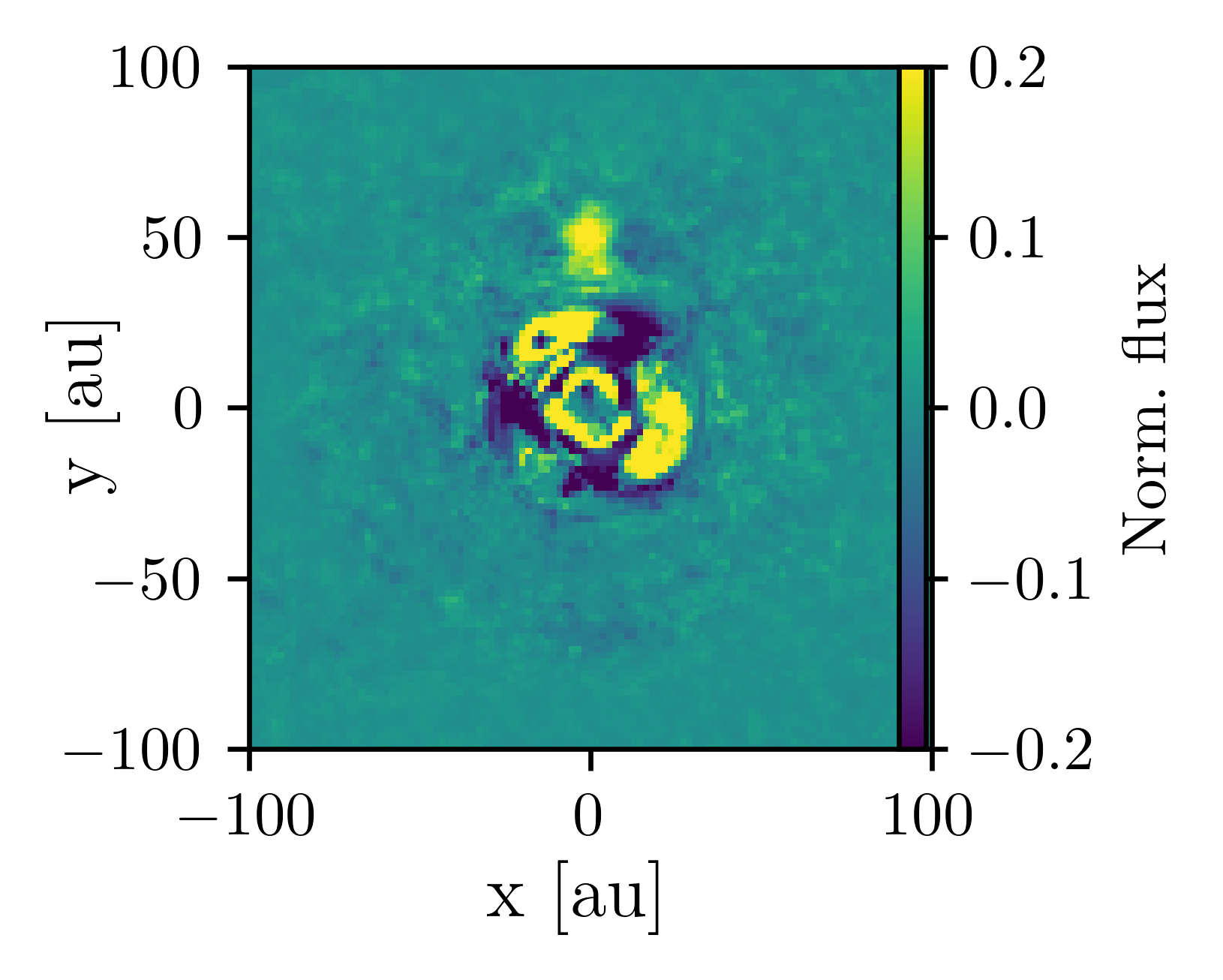}
    \end{subfigure}
    ~ 
    \hfill
    \begin{subfigure}[t]{6cm}
        \centering
        \includegraphics[width=0.95 \textwidth]{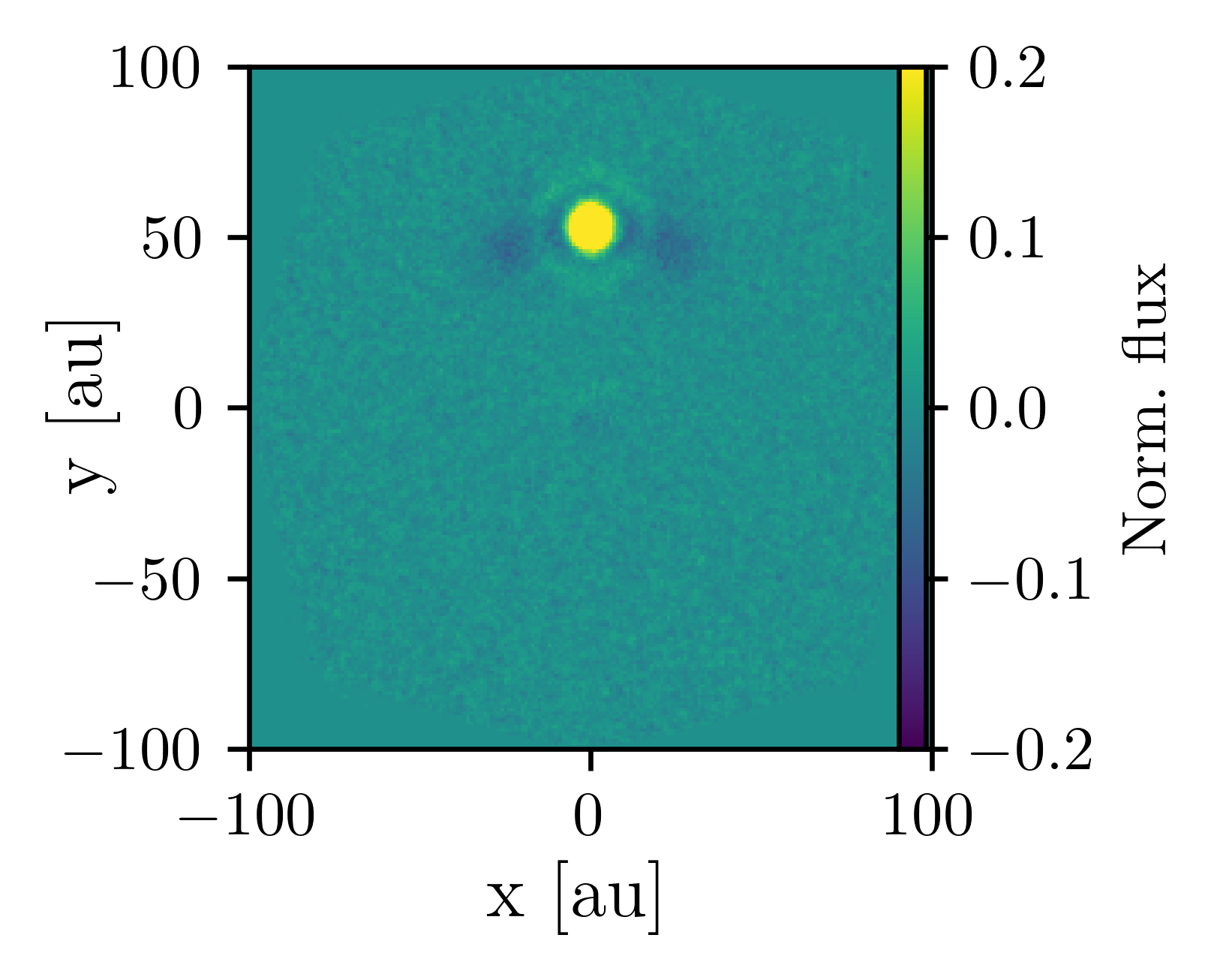}
    \end{subfigure}
    \caption{Simulated observations for the model with \(M_{\rm p } = 1 \,\text{M}_\text{J}, \,\,r_{\rm p } = 50 \,\text{au},\,\, \dot M_{\rm p } = 2\cdot 10^{-6}\, \text{M}_\text{J} \,\,\text{yr}^{-1}, \,\,M_{\text{CPD}} = 10^{-3}\, \text{M}_\text{J}, \,\, \text{and} \,\, M_{\text{CSD}} = 10^{-3} \,\text{M}_\odot\) in the L' band for ERIS (left) and in the N2 band for METIS (right).}
    \label{fig:adi_results}
\end{figure*}

\section{Discussion}\label{sec:discussion}
We examine the impact of the individual parameters on the flux contrast in the ideal flux maps between the gap and the CPD, as well as between the CPD and the star (Sect.~\ref{sec:param_impact}). These results are compared to those of KW22, who conducted a similar analysis at shorter VIS/NIR wavelengths, and \citet{zhu2015ApJ...799...16Z}, who provided theoretical SEDs of accreting CPDs at near- to mid-infrared wavelengths (Sect.~\ref{sec:comp_literature}). Finally, we assess the detectability of the simulated protoplanets using simulated ERIS and METIS observations (Sect.~\ref{sec:observability}).

\subsection{Parameter dependencies}\label{sec:param_impact}
To evaluate the detectability of the embedded protoplanets, we focus on two key flux ratios: (i) the contrast between the surrounding gap in the CSD and the CPD and (ii) the contrast between the CPD and the central star. A high gap-to-CPD contrast combined with a low CPD-to-star contrast represents the observationally most favorable scenario, as it corresponds to a bright CPD relative to its immediate surroundings and a faint central star. The contrasts were derived as follows: The CPD-to-star contrast is defined as the ratio of the pixel fluxes of the CPD and the star. For the gap-to-CPD contrast, we considered a sector of the protoplanetary disk centered on the CPD, with an angular width corresponding to the Hill sphere at the planet's position. The gap-to-CPD contrast was then calculated as the maximum ratio between the median radial profile of this sector and the remainder of the disk.

\begin{figure}
    \centering
    \includegraphics[width=0.95\linewidth]{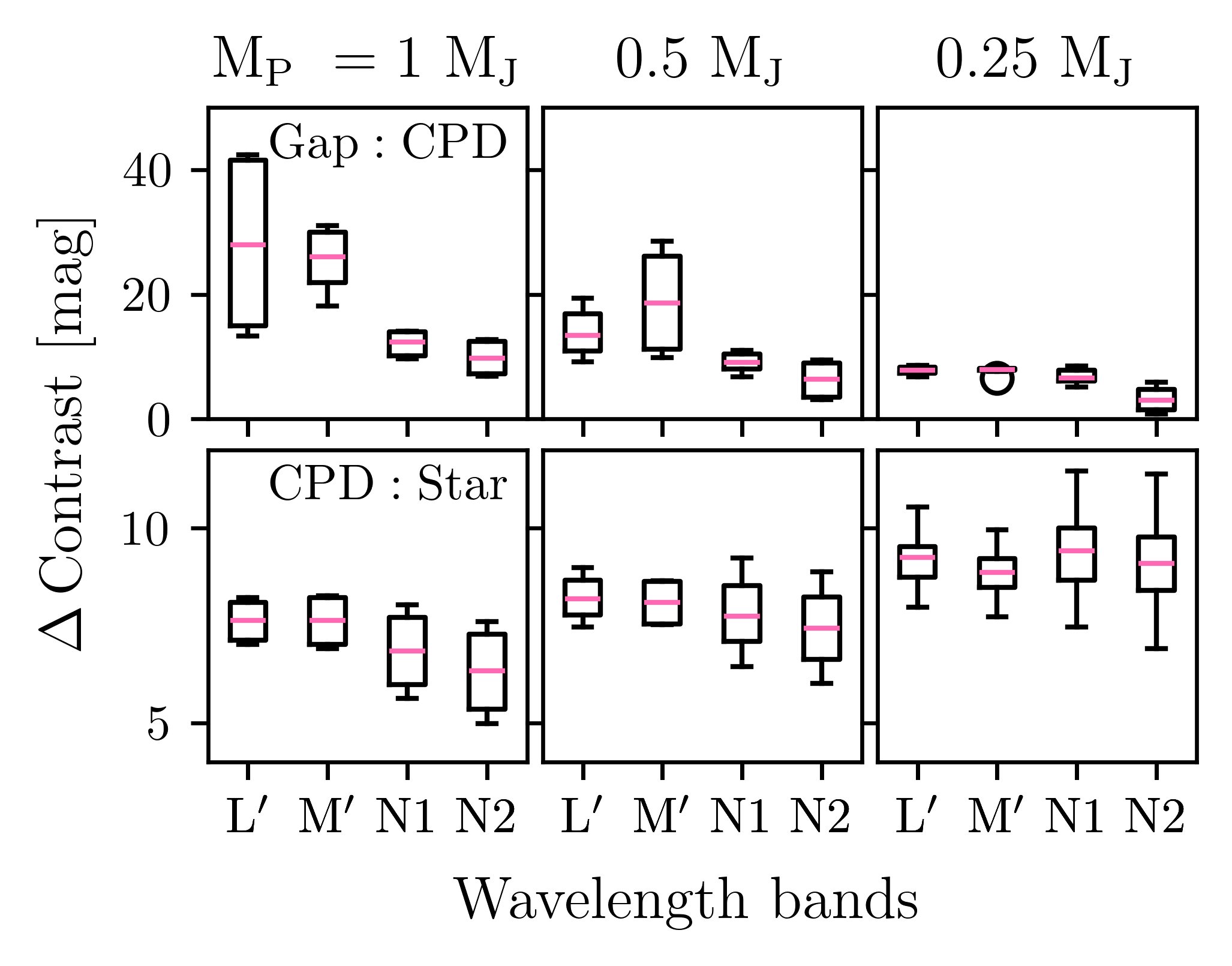}
    \caption{Gap-to-CPD contrast (top row) and CPD-to-star contrast (bottom row), grouped by planetary mass parameter (left to right: 1\MJ, 0.5\MJ, and 0.25 \MJ) for all simulations with the planet positioned at 50 au separation.}
    \label{fig:boxplot_M_P}
\end{figure}

\begin{figure*}[h]
    \centering
    \includegraphics[width=0.85\linewidth]{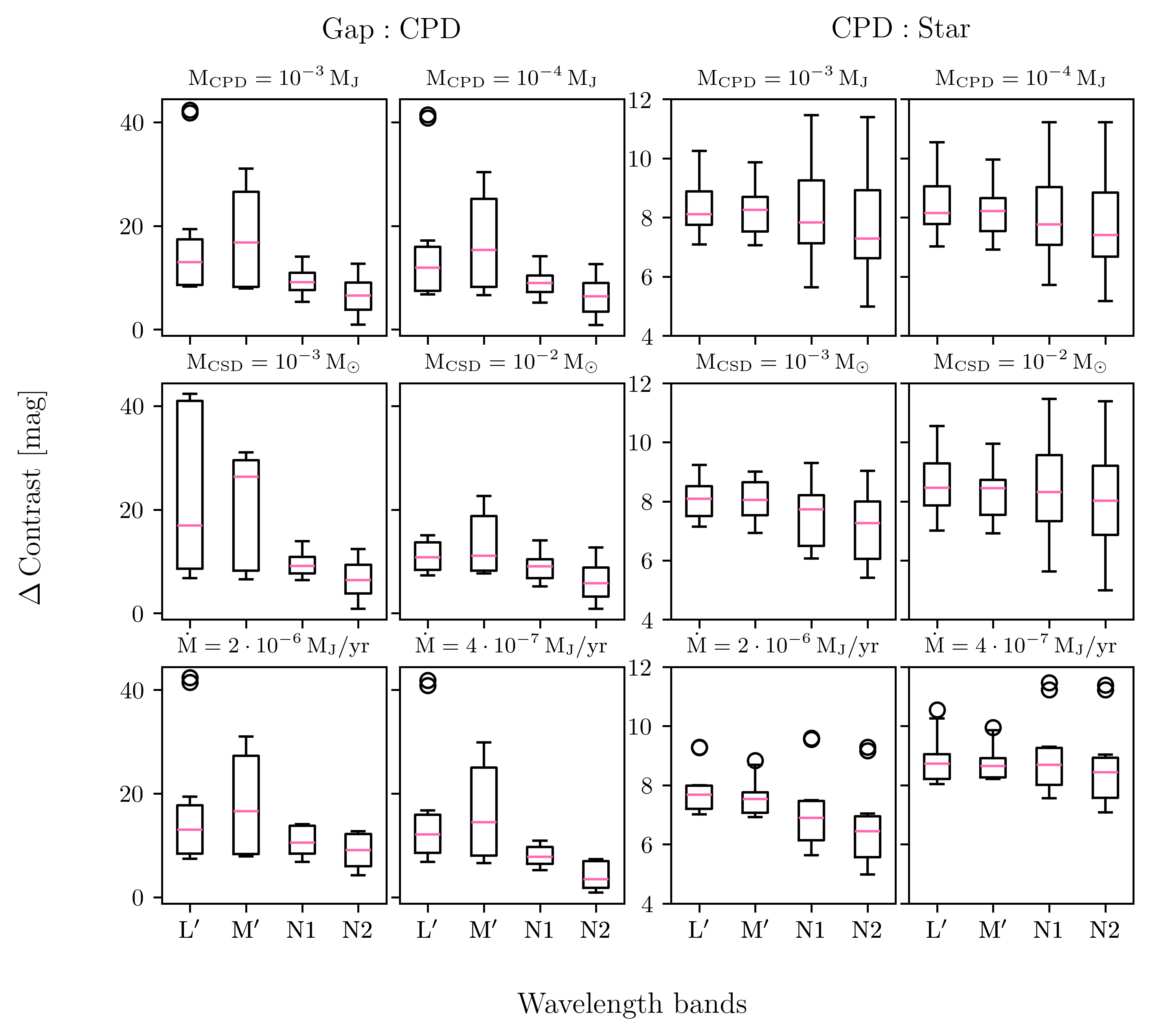}
    \caption{Box plots of the contrast values between the gap and the CPD (left column), and between the CPD and the star (right column) for all simulations with the planet positioned at 50 au separation, grouped per row by parameter (top to bottom: CPD mass, CSD mass, and accretion rate). }
    \label{fig:boxplot_all}
\end{figure*}

In the following subsections, we analyze the impact of each parameter - orbital radius, planetary mass, CPD mass, CSD mass, accretion rate, and disk inclination — on these contrasts. The results are presented as box plots in Figs.~\ref{fig:boxplot_M_P} to \ref{fig:boxplot_all}, which show the median, interquartile range (IQR), and outliers of the contrast distributions. For clarity, we focus on simulations with an orbital radius of 50~au in the main text, while results for 25~au and 100~au are provided in Appendix~\ref{app:contrast_boxplots} in Figs.~\ref{fig:boxplot_M_P_25} to \ref{fig:boxplot_all_100}.

\begin{figure}
    \centering
    \includegraphics[width=0.95\linewidth]{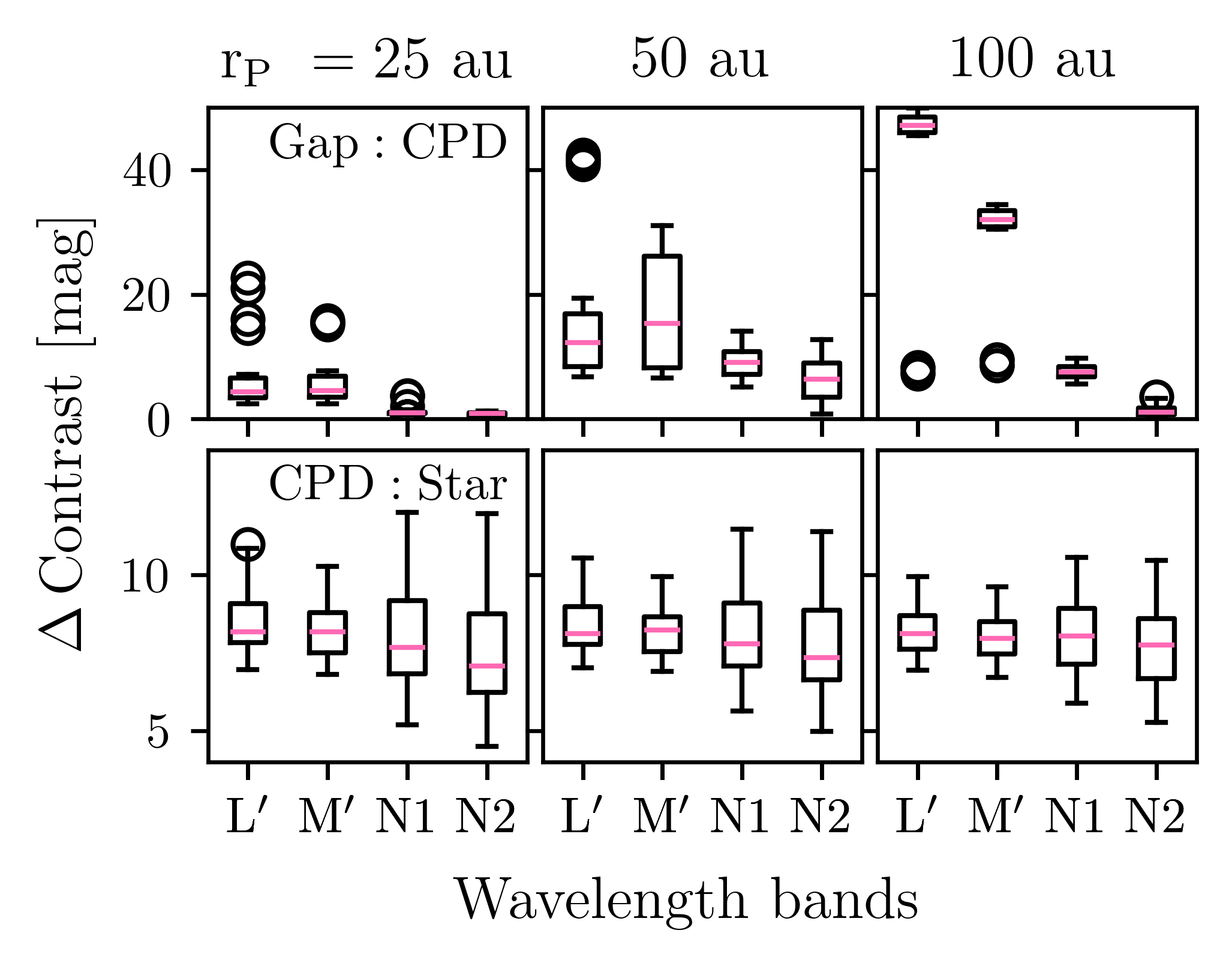}
    \caption{Gap-to-CPD contrast (top row) and CPD-to-star contrast (bottom row), grouped by planetary orbital separation (from left to right: 25 au, 50 au, and 100 au). Each box plot consists of up to four elements: (I) a red line indicating the median value; (II) a box centered on the median containing the middle 50\% of the data (IQR); (III) whiskers extending from the box to points within a maximum distance \(\Delta w\) from the median; and (IV) potential outliers beyond the whiskers. The whisker length \(\Delta w\) is defined as 1.5 times the IQR.}
    \label{fig:boxplot_distance}
\end{figure}

\subsubsection{Orbital radius}\label{sec:orbital_radius}
The orbital radius of the embedded protoplanet has a pronounced effect on the gap-to-CPD contrast, as illustrated in Fig.~\ref{fig:boxplot_distance}. At the smallest separation of 25~au, the gap-to-CPD contrast exhibits the lowest median values, with $\leq 5$ magnitudes across all wavelengths. This behavior arises because the higher density of the CSD at smaller radii absorbs or scatters a significant fraction of the CPD emission, reducing its relative brightness compared to the surrounding gap. Additionally, the proximity of the planet to the star results in a more optically thick environment, where the emission from the CPD is more strongly attenuated.

At an orbital separation of 50~au, the gap-to-CPD contrast increases significantly, with median values ranging between 11 and 15 magnitudes in the L$'$ and M$'$ bands and between 7 and 10 magnitudes in the N band. Here, the reduced density of the CSD at intermediate radii allows the CPD to stand out more prominently against the gap, enhancing the contrast. The contrast distribution in this case shows a broader IQR, particularly in the L$'$ band, indicating a stronger dependence on other parameters such as the CSD mass and accretion rate.

For the largest orbital radius of 100~au, the gap-to-CPD contrast reaches its highest median values, approaching 50 magnitudes in the L$'$ band and exceeding 30 magnitudes in the M$'$ band. In the N band, however, the contrast values remain at or below the median values observed for the 50~au case. At this separation, the CPD is embedded in a region of the disk with significantly lower density, minimizing the absorption and scattering of its emission. As a result, the CPD appears brighter relative to the surrounding gap in the L$'$ and M$'$ bands, leading to the highest observed contrasts. Conversely, the N band shows lower contrast values compared to simulations with smaller orbital radii, which can be attributed to the weaker thermal emission of the colder CPD and surrounding disk material. The surrounding gap region, while less dense, still contains sufficient material to emit thermally in the N band, reducing the relative brightness difference between the CPD and the gap.

The wavelength dependence of the gap-to-CPD contrast is also influenced by the orbital radius. At 25 au, the contrasts are almost uniform across all bands due to the dominating effect of the dense inner disk material. At larger radii, the contrasts in the L' and M' bands become higher than those in the N bands, reflecting the increased importance of scattering processes in the near-infrared at greater distances from the star.

The CPD-to-star contrast, which can be seen in the lower row of Fig.~\ref{fig:boxplot_distance}, shows only a slight dependence on the planetary orbital radius. The median contrast values for all cases and wavelength bands remain the same between \ca7 and 9 magnitudes, with the N-band contrasts being the lowest for the 25 au and 50 au cases. However, the IQR and the whiskers show a stronger influence of the orbital radius, where an increasing radius slightly decreases the size of the IQR and more strongly reduces the size of the whiskers. This indicates a stronger effect of the other simulation parameters on the contrast values for smaller orbital separations. This behavior can be explained by the reduced amount of disk material at larger radii, which limits the potential influence of the considered parameters on the contrast values.

These results demonstrate that the gap-to-CPD contrast is strongly enhanced at larger orbital radii, where the reduced density of the CSD allows the CPD to emit more freely. The CPD-to-star contrast, by comparison, is predominantly affected in the N band, where larger orbital radii reduce the impact of other disk parameters. 

\subsubsection{Planetary mass}\label{sec:pl_mass}
The planetary mass is a critical parameter influencing both the gap-to-CPD and CPD-to-star contrasts, with its impact varying across orbital radii. The effect of the planetary mass on the contrast values can be seen in Fig.~\ref{fig:boxplot_M_P} for all simulation with orbital radii of 50 au, and in Figs.~\ref{fig:boxplot_M_P_25} and \ref{fig:boxplot_all_100} in the appendix for the simulations with orbital radii of 25 au and 100 au.

At an orbital radius of 25 au (see Fig.~\ref{fig:boxplot_M_P_25}), the gap-to-CPD contrast exhibits a strong dependence on planetary mass. For a planetary mass of $1 M_J$, the median contrast values are highest, at \ca30 magnitudes in the L' and M' bands, and \ca 1 magnitude in the N band. As the planetary mass decreases to $0.5 M_J$ and $0.25 M_J$, the gap-to-CPD contrast decreases substantially in the L' and M' bands, with median values dropping to \ca5 magnitudes, while the median contrasts in the N band remain constant. This trend reflects the shallower gaps formed by lower-mass planets, which result in a less pronounced density reduction in the CSD and thus a lower contrast between the CPD and the surrounding gap.

The CPD-to-star contrast is lowest for the highest planetary mass of $1 M_J$, with median values \ca7 magnitudes in the L' and M' bands, and \ca6 magnitudes in the N band. As the planetary mass decreases to $0.5 M_J$ and $0.25 M_J$, the CPD-to-star contrast increases to approximately 9 magnitudes, across all considered wavelength bands. The higher contrast for lower-mass planets arises from the reduced brightness of the CPD, which makes it less distinguishable from the stellar emission.

At 50 au, the gap-to-CPD contrast (see Fig.~\ref{fig:boxplot_M_P}, top row) again shows a clear mass dependence, while the overall contrast values are higher compared to the 25 au case. For a $1 M_J$ planet, the median contrast values range between 25 and 30 magnitudes in the L' and M' bands, while for $0.5 M_J$ and $0.25 M_J$, the contrasts decrease to approximately 10 magnitudes. The median gap-to-CPD contrasts in the N band decrease from \ca10 magnitudes for a 1 \MJ planet to \ca 7 magnitudes at $8.01 \mu\mathrm{m}$ and \ca5 magnitudes at $10.75 \mu\mathrm{m}$ for the lower-mass planet simulations. The reduced contrast at this orbital radius can be attributed to the lower density of the CSD, which diminishes the relative brightness of the CPD against the gap. Nevertheless, the trend of increasing contrast with planetary mass remains consistent.

The CPD-to-star contrast for the 50 au cases (see Fig.~\ref{fig:boxplot_M_P}, bottom row) continues showing a clear dependence on planetary mass, with the lowest, i.e., observationally beneficial, contrasts observed for the highest planetary mass. For a $1 M_J$ planet, the median contrast values are around 7 magnitudes, while for $0.5 M_J$ and $0.25 M_J$, the contrasts increase to approximately 8 and 9 magnitudes, respectively. The trend is similar to that at 25 au, with smaller whiskers, i.e., less spread of contrast values, for the N band simulations.

The 100 au cases show the highest gap-to-CPD contrast for all planetary masses in the L' and M' band, compared to the other orbital radii, while the dependence on planetary mass is only evident for the lowest-mass cases. For a $1 M_J$ and $0.5 M_J$ planet, the median contrast values reach 50 magnitudes in the L' and M' bands, while for the $0.25 M_J$ cases, the median contrasts lie at \ca20 to \ca28 magnitudes, with large IQRs of up to 40 magnitudes. The N-band contrasts remain similar for all mass cases with a median value of \ca5 and \ca 1 magnitude, respectively. The high contrast values at this orbital radius are due to the low density of the CSD in the outer regions, which allows the CPD to emit more freely.

In summary, higher planetary masses enhance the detectability of the CPD by increasing the gap-to-CPD contrast and decreasing the CPD-to-star contrast. At shorter orbital radii the mass-dependent effect on the CPD-to-star contrasts is stronger, due to the increase in stellar flux interacting with the CPD. For larger orbital radii, the decrease in disk material in the gap increases the mass dependency on the gap-to-CPD contrast. The wavelength dependence of these contrasts further highlights the importance of multiband observations to fully characterize the properties of embedded protoplanets and their CPDs.

\subsubsection{Circumplanetary disk mass}\label{sec:cpd_mass}

The CPD mass has a smaller, secondary influence on the contrast values compared to the planetary mass. Below, we analyze its effect on both the gap-to-CPD and CPD-to-star contrasts for the three groups of simulations at orbital radii of 25 au, 50 au, and 100 au, as shown in the top row of Figs.~\ref{fig:boxplot_all}, \ref{fig:boxplot_all_25}, and \ref{fig:boxplot_all_100}.

The gap-to-CPD contrast differs little between the two parameter values of $10^{-3}\,M_J$ and $10^{-4}\,M_J$, with an increase of $\leq$ 1 magnitude for the median contrast values for all simulations. While the median contrast value differs between the orbital radii cases and the wavelength bands (e.g., for the L' and M' bands, the median contrast is 5 magnitudes in the 25 au case, 15 to 20 magnitudes in the 50 au case, and 30 to 40 magnitudes in the 100 au case), the effect of the CPD mass remains weak in each case.

This behavior is consistent in the CPD-to-star contrast, where the median contrast lies at around 8 magnitudes for all wavelengths and orbital radii, and differs at most 1 magnitude in the N band in the 100 au case. At an orbital radius of 25 au, increasing the CPD mass slightly reduces the whiskers, indicating less spread in the contrast values and thus a stronger influence of the CPD mass.

Overall, the CPD mass is not the dominant parameter in determining the detectability of embedded protoplanets, as the high optical depths limit its impact. However, it can still influence the observability, particularly in the mid-infrared bands at larger orbital radii. For optimal detection, observations should prioritize systems with higher CPD masses, as these provide slightly better contrasts, particularly in cases where the planetary mass and orbital radius are already favorable. 

\subsubsection{Circumstellar disk mass}\label{sec:csd_mass}

The optical depth and density structure of the CSD play a pivotal role in shaping the observed contrast values. In the following, we examine how the variation of the CSD mass influences the gap-to-CPD and CPD-to-star contrasts, as depicted in the second row of Figs.~\ref{fig:boxplot_all}, \ref{fig:boxplot_all_25}, and \ref{fig:boxplot_all_100}.

For the simulations with an orbital radius of 25 au, the gap-to-CPD contrast exhibits a strong dependence on the CSD mass. For a lower CSD mass of $10^{-3} M_{\odot}$, the median contrast values in the L' and M' bands are lower, at <5 magnitudes, while for the higher CSD mass of $10^{-2} M_{\odot}$ the median contrasts are >5 magnitudes. The IQR, on the other hand, is larger for the lower CSD mass, with the whiskers reaching 20 magnitudes in the L' band. This is due to the reduced optical depth of the CSD, which allows the CPD to stand out more prominently against the gap and thus granting other parameters the ability to influence the contrast. In contrast, for a higher CSD mass of $10^{-2} M_{\odot}$, the denser CSD material absorbs and scatters more of the emission of the CPD, reducing its relative brightness and possible influences of the other parameters.

Due to the reduced optical depth of the CSD at the lower CSD mass of $10^{-3} M_{\odot}$, allowing the CPD to emit more freely and making it brighter relative to the star, the CPD-to-star contrast is lower, with median values around 7 to 8 magnitudes. For a higher CSD mass of $10^{-2} M_{\odot}$, the median contrast values increase to approximately 8 to 9 magnitudes, as the denser CSD material absorbs more of the CPD emission, reducing its relative brightness.

The N-band contrasts are noteworthy for the 25 au case, since they are nearly unaffected by the CSD mass in the gap-to-CPD contrasts, with only one data point changing noticeably. On the other hand, for the CPD-to-star contrasts, the N band shows the greatest impact of the considered wavelength bands, by increasing the IQR slightly, and the whisker size strongly. 

The median gap-to-CPD contrast values of the simulations with the larger orbital radii range from \ca 18 magnitudes (low CSD mass) and \ca 10 magnitudes (high CSD mass) in the L' band for the 50 au case, up to \ca 48 magnitudes (both CSD masses) for the 100 au case. For both groups, the N-band contrasts remain similar for both CSD masses. 

The CPD-to-star contrasts show the same behavior as for the simulations with the orbital radius of 25 au, where the median values remain largely unaffected by the change in CSD mass, while the whisker size in the N band increases for the higher CSD mass. This indicates a large spread of contrast values and provides an opportunity to probe the impact of the other disk parameters.

In summary, the CSD mass is an important parameter for the detectability of embedded protoplanets, particularly at shorter orbital radii. Observations targeting systems with lower CSD masses are more likely to yield higher gap-to-CPD contrasts and lower CPD-to-star contrasts, thereby improving the detectability of the CPD. However, at larger orbital radii, the influence of the CSD mass diminishes, and other parameters such as planetary mass and accretion rate become more dominant in determining the observability.

\subsubsection{Accretion rate}\label{sec:accr_rate}

The accretion rate onto the protoplanet significantly influences both the gap-to-CPD and CPD-to-star contrasts, with its effects varying across orbital radii and wavelength bands. Below, we analyze its impact based on the bottom row of box plots in Figs.~\ref{fig:boxplot_all} (50 au), \ref{fig:boxplot_all_25} (25 au), and \ref{fig:boxplot_all_100} (100 au).

The median gap-to-CPD contrasts across all orbital radii and considered wavelengths are largely unaffected by the accretion rate, with a change of <1 magnitude between the parameter values. Minor changes in the IQR exist, while singular outliers in the 25 au simulations decrease more than one magnitude for an increased accretion rate.

The CPD-to-star contrast is considerably stronger affected by the accretion rate.
Here, an increase in the accretion rate causes the median contrast value across all considered orbital radii cases to decrease by \ca1.5 magnitudes in the L' and M' band, and by up to \ca2.5 magnitudes in the N band. None of the IQR, whiskers, or outliers change, thus indicating the predominant impact of the accretion rate on the contrast values across all considered wavelength bands.

For the CPD-to-star contrast, higher accretion rates lead to lower contrasts, as the increased brightness of the CPD makes it more detectable against the stellar flux. This trend is consistent across all orbital radii but is most significant in the N band, where the thermal emission from the CPD is dominant. Additionally, for higher accretion rates, the variation of the median contrast values with wavelength is higher. At larger orbital radii, the influence of the accretion rate on the CPD-to-star contrast is particularly strong, as the reduced stellar flux and lower temperatures in the outer regions make the brightness differences more apparent. 

The accretion rate is the dominant parameter to determine the detectability of embedded protoplanets, especially in the N band. Observations targeting systems with higher accretion rates are more likely to yield higher gap-to-CPD contrasts and lower CPD-to-star contrasts, thereby improving the detectability of the CPD.

\subsubsection{Disk inclination}\label{sec:incl}
\begin{figure}
    \centering
    \includegraphics[width=0.75\linewidth]{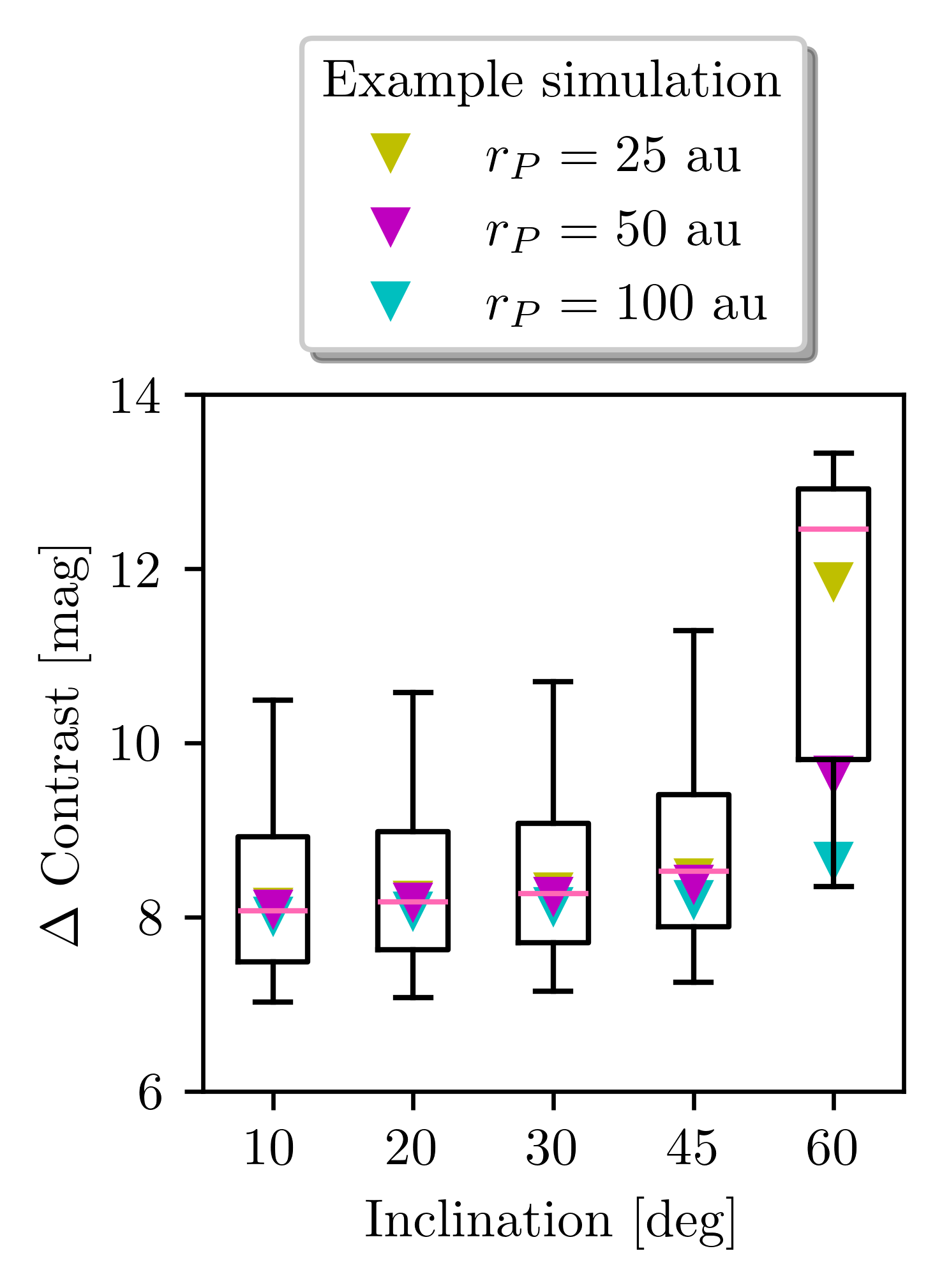}
    \caption{CPD-to-star contrast vs. disk inclination in the $L^{\prime}$ band, shown as box plots for all simulations with the planet at 50 au. The colored triangles correspond to the individual contrast values of the simulations with \(M_{\rm p } = 1 \,\text{M}_\text{J}, \,\,\dot M_{\rm p } = 4\cdot 10^{-7}\, \text{M}_\text{J} \,\,\text{yr}^{-1}, \,\,M_{\text{CPD}} = 10^{-4}\, \text{M}_\text{J}, \,\, \text{and} \,\, M_{\text{CSD}} = 10^{-} \,\text{M}_\odot\) at three orbital distances of 25, 50, and 100 au.}
    \label{fig:inclination}
\end{figure}

As the inclination of the system impacts the paths of radiation throughout the disk toward the observer, the case of a face-on disk may be regarded as a best-case situation to observe embedded protoplanets for this considered model. Due to the absence of disk material in the line of sight in this model, there arise highly advantageous conditions for face-on observations.
We therefor analyze flux maps with different degrees of inclination to achieve a more robust understanding of potentially observable CPD-to-star flux contrasts.
The effect on the CPD-to-star contrast of inclinations between 10° and 60° is shown in Fig.~\ref{fig:inclination}, while the Appendix \ref{app:inclination_fluxmaps} gives an overview of some flux maps with different degrees of inclination. These angles depict a realistic sample of inclinations of observed CSDs, such as HD\,169142 at 13° \citep{Raman_2006}, MWC\,758 at 21° \citep{Isella_2010}, HD\,100453 at 30° \citep{vanderplas2019A&A...624A..33V}, HL\,Tau at 47° \citep{Brogan_2015}, and AA\,Tau at 59° \citep{Loomis_2017}.

The shown box plots correspond to all simulations with the planet located at 50 au.
An increase in inclination causes an increase in median contrast from \ca 9 magnitudes at 10° to \ca 13 magnitudes at 60° inclination.
This effect remains small for inclinations below 45°, with a change in median contrast of <\,0.5 magnitudes, whereas a large inclination of 60° causes a further increase in contrast of \ca 4 magnitudes.
The change in contrast is caused by the increase in disk material in the line-of-sight to the observer, which mainly affects the planetary flux component, while the stellar flux component remains near constant.

The colored triangles in Fig.~\ref{fig:inclination} correspond to the $L^{\prime}$ CPD-to-star contrast values of the three simulations with \(M_{\rm p } = 1 \,\text{M}_\text{J}, \,\,\dot M_{\rm p } = 4\cdot 10^{-7}\, \text{M}_\text{J} \,\,\text{yr}^{-1}, \,\,M_{\text{CPD}} = 10^{-4}\, \text{M}_\text{J}, \,\, \text{and} \,\, M_{\text{CSD}} = 10^{-2} \,\text{M}_\odot\), with the planet positioned at 25 au (\textit{yellow}), 50 au (\textit{magenta}), and 100 au (\textit{cyan}). 
While these contrast values remain similar for inclinations below 45°, the inclination of 60° shows a noticeable influence of the orbital position of the planet. Here, the simulation with the planet located at 25 au shows a major increase in contrast, i.e., with the planet becoming more difficult to observe. The simulation with the planet at 50 au shows a less pronounced increase in contrast, while the simulation with the planet at 100 au shows an even smaller increase. 
This effect can be explained by the increase in disk material at shorter distances to the star, which causes an increase in optical depth for inclined lines of sight, and thus a strongly diminished planetary flux. Conversely, planets at larger orbital radii are surrounded by less disk material, reducing the impact on optical depth.
Together, these findings suggest that the embedded planets remain observable for disk inclinations up to 45° for all considered planetary orbital radii, and even beyond that for planets at greater orbital distances.

\subsection{Comparison to previous studies}\label{sec:comp_literature}

KW22 established a foundational analysis of protoplanet detectability in the VIS/NIR range, focusing on optical depth and scattered light. This study complements their work by examining thermal emission and wavelength-dependent effects in the mid-infrared, offering a more comprehensive understanding of embedded protoplanet detectability and characterization.

KW22 identify the planetary mass as a critical parameter, with higher masses improving detectability, particularly at longer wavelengths such as the K band ($2.11\,\mu$m), where the reduced optical depth enhances the visibility for far-out planets. They find that the optical band (652\,nm) is sensitive to planetary mass variations, while additionally best suited to characterize the accretion rate, since scattered light and accretion luminosity are more pronounced in that band. The CPD mass has the smallest impact on contrast, making it the most challenging parameter to characterize in the VIS/NIR range. However, the K' band ($2.11\,\mu$m) is identified as the most useful wavelength for the CPD mass characterization, as changes in the CPD mass primarily affect thermal radiation, which is more detectable at longer wavelengths. The CSD mass plays a crucial role in detectability: lower masses improve detectability by reducing optical depth, while higher masses can enhance the CPD-to-star contrast for far-out planets due to optical depth effects. KW22 emphasizes the potential of this band for future detections, particularly with SPHERE/IRDIS, and advocated for multiwavelength observations for robust characterization.

Building upon these findings, this work expands the analysis to the near- and mid-infrared wavelengths. Similar to KW22, our study confirms that planetary mass is the dominant parameter influencing both the contrast between the CPD and the surrounding gap, as well as the CPD-to-star contrast. However, this work reveals a more nuanced wavelength-dependent behavior: higher planetary masses result in lower median contrasts in the N bands compared to the L' band, suggesting that thermal emission from the CPD plays a significant role at longer wavelengths.

While KW22 find that the accretion rate has a relatively weak impact on contrast, this study demonstrates its strong influence in the N bands. Higher accretion rates increase the thermal emission from the CPD, enhancing detectability at longer wavelengths. For systems with high accretion rates, N-band contrasts are lower compared to the L’ band, indicating the dominance of thermal contributions from the CPD at these wavelengths.

Regarding the CPD mass, KW22 report minimal impact on measured contrast values, making it difficult to characterize in the VIS/NIR range. They suggest that the K' band is the most useful for characterizing the CPD mass due to its sensitivity to thermal radiation. This work, however, finds that while the CPD mass has a minor but noticeable effect on observed contrasts, its influence varies with wavelength. For systems with high CPD masses, the median contrasts in the L' and M' bands decrease, likely due to increased thermal emission and optical depth within the CPD. This effect is less pronounced in the N bands, where thermal emission from the CPD is already significant. 

The mass of the CSD is shown in this work to influence the median contrasts for all considered wavelengths, while higher CSD masses additionally increase the spread of contrasts in the N bands due to increased scattering and extinction within the disk. This aligns with the findings of KW22, who also emphasize the critical role of CSD mass in detectability. However, this work further clarifies that the L' and M' bands are most sensitive to changes in CSD mass, with higher masses reducing the detectability of the planet due to increased optical depth. KW22 note that while lower CSD masses generally improve detectability, higher CSD masses can enhance the CPD-to-star contrast for far-out planets due to optical depth effects, particularly in the optical band (652\,nm).

The theoretical work by \citet{zhu2015ApJ...799...16Z} demonstrates that accreting CPDs can outshine their host planets at near- to mid-infrared wavelengths, particularly when the accretion rate exceeds $\dot{M} \gtrsim 10^{-10} \, M_{\odot} \, \text{yr}^{-1}$. Their SEDs exhibit flatter slopes in the L’, M, and N bands compared to those of brown dwarfs or planets, providing a key observational signature. 
Our study builds upon this foundation by incorporating radiative transfer simulations of embedded protoplanets within CSDs, including realistic gap structures and instrument-specific simulations for VLT/ERIS and ELT/METIS. We confirm that planetary mass is the dominant parameter influencing detectability, while the accretion rate significantly affects contrasts in the N band due to enhanced thermal emission from the CPD. 

Unlike \citet{zhu2015ApJ...799...16Z}, who focuses on isolated CPDs, our work accounts for the optical depth effects of the surrounding CSD, showing that higher CSD masses reduce contrasts in the L’ and M bands. Furthermore, our ADI simulations reveal that ERIS and METIS can recover planetary signals in most cases, with METIS providing superior flux reconstruction in the L’ band. However, detecting low-mass planets ($0.25 \, \rm{M_J}$) in the N band remains challenging due to faint residuals, aligning with the emphasis on the need for multiwavelength observations to maximize detection potential of \citet{zhu2015ApJ...799...16Z}. 

\subsection{Observability}\label{sec:observability}
\begin{figure}
    \centering
    \includegraphics[width=0.95\linewidth]{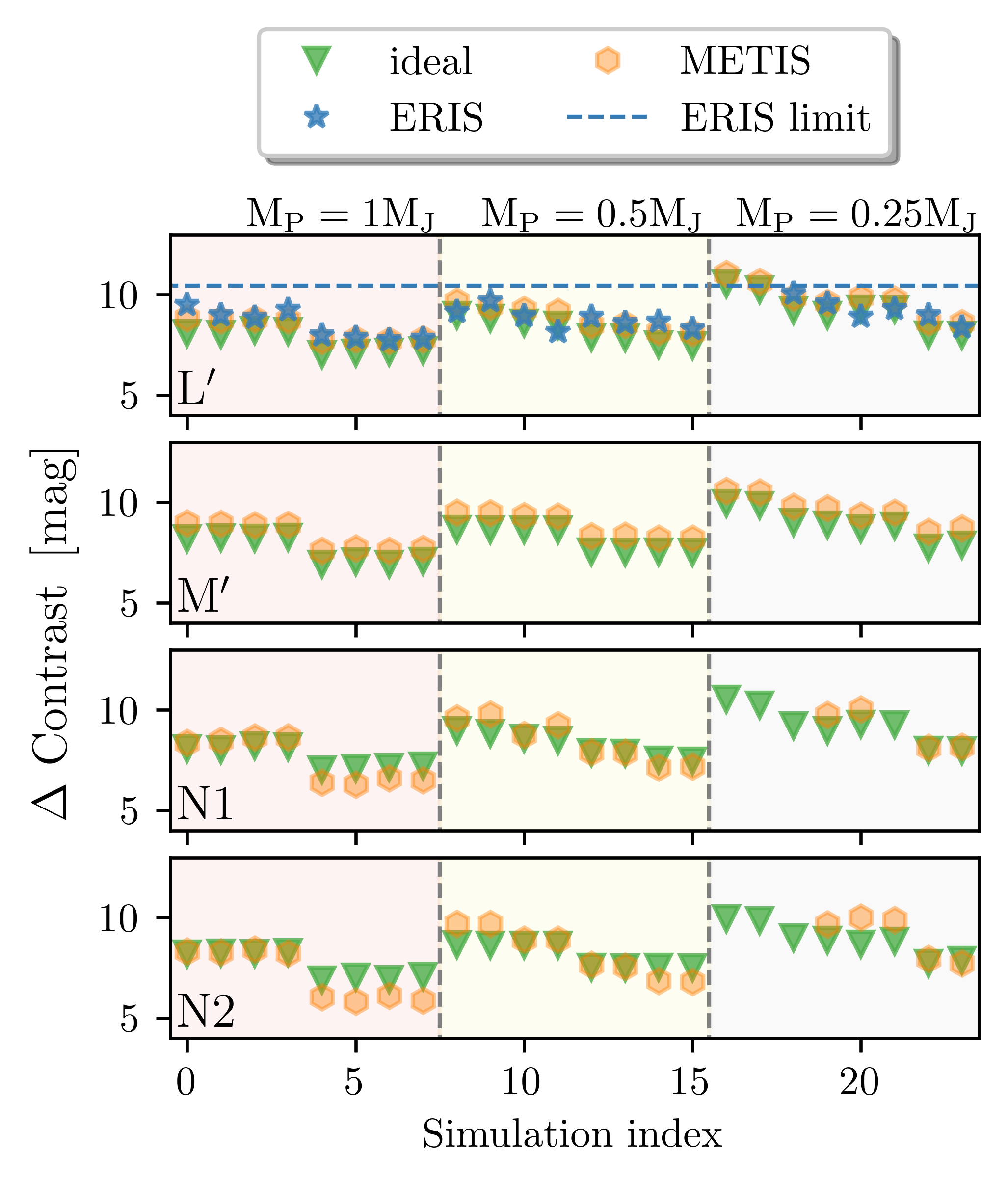}
    \caption{Simulated ERIS (\textit{blue}) and METIS (\textit{orange}) CPD-to-star contrasts for the 50 au cases, with the ERIS detection limit (\textit{dashed blue line}) and the ideal contrasts (\textit{green}) for comparison. The parameter setup for each simulation is detailed in Appendix~\ref{app:param_overview}.}
    \label{fig:eris_metis_adi_results}    
\end{figure}

Figure~\ref{fig:eris_metis_adi_results} presents the results of the ADI algorithms for simulated ERIS and METIS observations for all simulations with the planet located at an orbital radius of 50 au, organized by wavelength band. The results of the other simulations can be found in Fig. \ref{fig:eris_metis_adi_results_25} for the 25 au case and Fig.~\ref{fig:eris_metis_adi_results_100} for the 100 au case.

The different symbols indicate the flux contrasts between the CPD and the star, with values derived from the ideal flux maps (\textit{green triangles}), simulated ERIS observations (\textit{blue stars}), and simulated METIS observations (\textit{orange circles}). The dashed blue line in the top plot marks the ERIS detection limit for an object at the orbital position of the planet in the ideal flux maps. Each simulation corresponds to a specific parameter setup detailed in Appendix~\ref{app:param_overview}.

The contrast values here were calculated as the ratio of stellar flux estimated from the median ADI image, to planetary flux extracted from the ADI residuals. The stellar flux was derived by integrating the inner region of the median image, with an additional correction for ERIS to account for the effect of the coronagraph and recover the true stellar flux. The planetary flux was estimated by summing residual flux within a defined radius around the position of the planet in the ADI results. For METIS, this radius was 55 mas in the L’ and M’ bands and 54.4 mas in the N band; for ERIS, a radius of 91 mas was used.

Figures~\ref{fig:eris_metis_adi_results}, \ref{fig:eris_metis_adi_results_25}, and \ref{fig:eris_metis_adi_results_100} reveal that most ADI-estimated contrasts exceed the ideal contrasts, reflecting an underestimation of the planetary flux in the majority of cases, while the other cases indicate an underestimation of the stellar flux component. This effect is caused by difficulties of estimating and subtracting the correct median flux from during the ADI process. 

For the simulated ERIS observations, the ADI algorithm successfully reconstructed planetary flux signals for all parameter combinations in the 100 au case and for all but two in the 50 au case, while mostly underestimating the planetary flux component. All reconstructed contrasts in the 100 au case further lie below the corresponding detection limit of $11.85$ magnitudes, while the 50 au case features two cases above the corresponding detection limit of $10.43$ magnitudes. 
For the 25 au case, one feature of the ERIS PSF (Fig.~\ref{fig:sim_observations}, left) covered the planetary flux component and required a sufficiently strong CPD flux to reconstruct the signal. This was only successful in two cases (simulation index 4 and 5), corresponding to the strongest CPD flux, and additionally overestimated the CPD-to-star contrast. Since all ideal contrast values in the L' band already lie beyond the corresponding ERIS detection limit of $6.82$ magnitudes, any potential signal in the other simulated observations would further need to strongly overestimate the CPD-to-star contrast to be detectable. This suggests a preference toward larger orbital separations for ERIS, and potential observability of the embedded protoplanets for most parameter combinations in these cases.

For METIS in the L’ band in the 50 au case (see Fig.~\ref{fig:eris_metis_adi_results}, top row), the ADI algorithm produced contrast values closer to the ideal ones than those for ERIS, indicating improved observability over ERIS, while the opposite effect can be seen in the 100 au case (see Fig.~\ref{fig:eris_metis_adi_results_100}, top row). In the L’ and M’ bands, METIS residuals showed clear planetary signals for nearly all models, though contrasts remained offset toward larger than ideal values, due to challenges in accurately reconstructing planetary flux, which was influenced by the simulated noise and technical effects such as the flux map rotation and resizing.

However, in seven cases (indices 16, 17, 18, and 21 in the N1 band, indices 16, 17, and 18 in the N2 band for the 50 au case, and indices 16 and 17 for all wavelengths in the 25 au case), models with small planetary masses failed to produce detectable planetary flux signals distinguishable from the background noise in the ADI residuals. This limitation arises from a weak planetary flux signal, compared to the other models. 

The ADI analysis reveals that ERIS can potentially detect planetary signals across most simulated cases for larger planetary orbital separations, despite some underestimation of flux. METIS shows improved flux recovery in the L' band for planets at shorter orbital separations, though detection of planets with low masses (0.25 \& 0.5 \MJ) depends predominantly on the accretion rate (non-detections for $ 4\cdot 10^{-7} \rm \,\,M_J \,\,yr^{-1}$) and CSD mass (non-detections for $ 10^{-2} \,\,\rm M_\odot $) in the N bands. Overall, larger orbital separations of the planet show preferential observational conditions for both instruments, with a higher rate of successfully reconstructed planetary signals and more accurately reconstructed contrasts.

\section{Summary and conclusion}\label{sec:conclusion}
We investigated the observability of embedded protoplanets in protoplanetary disks through radiative transfer simulations and synthetic observations using ERIS and METIS. Building on the work of KW22, we expanded the analysis to additional wavelengths in the near- and mid-infrared and explored the influence of key physical parameters on both flux distributions and detectability. For this purpose we performed MCRT simulations using the Mol3D code \citep{ober2015A&A...579A.105O} for 72 models at 4 observing wavelengths each ($3.58\,\mu$m, $4.73\,\mu$m, $8.01\,\mu$m, and $10.75\,\mu$m). The models are based on a detailed dust density distribution of a CSD hosting an accreting massive protoplanet with its CPD inside a gap at orbital distances of 25, 50, and 100 au.

We systematically analyzed the influence of physical parameters (accretion rate, CPD mass, CSD mass, planet mass, and orbital radius) on the resulting flux contrasts. Two key flux ratios were investigated: (i) the contrast between the CPD and the surrounding gap, and (ii) the contrast between the CPD and the central star. 

The planet mass emerges as the dominant parameter influencing both contrast types, with higher masses resulting in brighter CPDs and deeper gaps across all wavelengths. The accretion rate is particularly relevant in the N band, while the CSD mass most strongly affects contrasts in the L' and M' bands. The CPD mass has a comparatively minor but still noticeable effect. The orbital radius influences the absolute values of the different contrasts but otherwise exhibits the same general trends as the other parameters. The effect of the orbital separation of the planet is strongest on the gap-to-CPD contrast and is only weakly noticeable in the N-band CPD-to-star contrast. 
Considering different angles of disk inclination, we find the median CPD-to-star contrast to only marginally decrease by <0.5 magnitudes for inclinations up to 45°, with a greater decrease of 4 magnitudes at 60°. Test cases for planets at 25 and 100 au orbital separations show that the contrast values are more affected by the inclination at smaller separations and only decrease by <1 magnitude at a 60° inclination in the 100 au case.

Comparing the results of this study to those of KW22, who emphasize the role of optical depth and scattered light particularly in the optical (652\,nm) and K' ($2.11\,\mu$m) bands, this work highlights the dominance of thermal emission in the mid-infrared. Here, higher planetary masses and accretion rates lead to lower contrasts in the N bands due to enhanced CPD emission. Both studies agree that planetary mass is the most critical parameter. However, this work demonstrates its stronger influence on thermal signatures at longer wavelengths, whereas KW22 focus on its impact on optical depth. Similarly, \citet{zhu2015ApJ...799...16Z} theoretically derived SEDs of accreting CPDs, showing that their emission can dominate over the planet itself at near- to mid-infrared wavelengths. The flatter SED slopes in the L’, M, and N bands enable distinction from planetary or stellar sources. While the work of \citet{zhu2015ApJ...799...16Z} focused on isolated CPDs, our study confirms these findings in the context of embedded protoplanets within CSDs, demonstrating that multiwavelength observations combining near- and mid-infrared data are essential for a robust detection and characterization of forming planets and their circumplanetary environments.

Using an ADI algorithm, we simulated realistic observations considering the ERIS and METIS instruments.
The ADI results show that most simulated ERIS cases for planets at shorter orbital separations produce detectable residuals of the planet, with estimated contrasts falling below the detection threshold. 
METIS performs well in the L' band, with contrast values closer to those in the ideal flux maps than for the simulated ERIS observations for planets with closer orbits. However, detectability is more limited in the N bands for planets orbiting at 25 au, particularly for models with low-mass planets. For example, the residuals for a 0.25 \MJ \,\,planet falls below the noise level when the accretion rate is low ($4\cdot10^{-7} \rm \,\,M_J \,\, yr^{-1}$), and the CSD mass is high ($10^{-2} \rm \,\,M_{\odot}$). With the same CSD mass and accretion rate, even a planet as massive as 0.5 \MJ shows no detectable residual if the CPD mass is $10^{-4} \rm \,\,M_J$. Both instruments show improved potential observability for larger orbital separations of the simulated planets, while METIS still performs well even at 25 au.

To summarize, our study demonstrates the importance of multiwavelength observations and advanced post-processing techniques for detecting and characterizing embedded protoplanets. The obtained results contribute to a more nuanced comprehension of the observational challenges and opportunities for contemporary and future instruments such as ERIS and METIS, particularly in the identification of low-mass protoplanets in protoplanetary disks.

\begin{acknowledgements}
The authors gratefully acknowledge the preliminary work of A. Krieger, as well as his technical support during the development of this study. We thank Francesco Maio for verifying the potential observability of the simulated flux maps using the Vortex Image Processing package.
\end{acknowledgements}

\bibliography{references}
\newpage

\begin{appendix}
\onecolumn
\section{Parameter overview}\label{app:param_overview}

\begin{table}[h]
    \centering
    \caption{Parameter overview for each model}
    \begin{tabular}{c|c c c c}
         Index& $M_{\rm p } \,\,[\text{M}_\text{J}]$ & $\dot M_{\rm p } \,\,[\text{M}_\text{J}\, \text{yr}^{-1}]$ & $M_{\text{CPD}} \,\, [\text{M}_\text{J}]$ & $M_{\text{CSD}} \,\, [\text{M}_\odot]$    \\
         \hline
         0& $1$ & $4\cdot10^{-7}$&$10^{-4}$&$10^{-2}$\\
         1& $1$ & $4\cdot10^{-7}$&$10^{-3}$&$10^{-2}$\\
         2& $1$ & $4\cdot10^{-7}$&$10^{-4}$&$10^{-3}$\\
         3& $1$ & $4\cdot10^{-7}$&$10^{-3}$&$10^{-3}$\\
         4& $1$ & $2\cdot10^{-6}$&$10^{-4}$&$10^{-2}$\\
         5& $1$ & $2\cdot10^{-6}$&$10^{-3}$&$10^{-2}$\\
         6& $1$ & $2\cdot10^{-6}$&$10^{-4}$&$10^{-3}$\\
         7& $1$ & $2\cdot10^{-6}$&$10^{-3}$&$10^{-3}$\\
        \hline 
         8& $0.5$ & $4\cdot10^{-7}$&$10^{-4}$&$10^{-2}$\\
         9& $0.5$ & $4\cdot10^{-7}$&$10^{-3}$&$10^{-2}$\\
        10& $0.5$ & $4\cdot10^{-7}$&$10^{-4}$&$10^{-3}$\\
        11& $0.5$ & $4\cdot10^{-7}$&$10^{-3}$&$10^{-3}$\\
        12& $0.5$ & $2\cdot10^{-6}$&$10^{-4}$&$10^{-2}$\\
        13& $0.5$ & $2\cdot10^{-6}$&$10^{-3}$&$10^{-2}$\\
        14& $0.5$ & $2\cdot10^{-6}$&$10^{-4}$&$10^{-3}$\\
        15& $0.5$ & $2\cdot10^{-6}$&$10^{-3}$&$10^{-3}$\\         
        \hline
        16& $0.25$ & $4\cdot10^{-7}$&$10^{-4}$&$10^{-2}$\\
        17& $0.25$ & $4\cdot10^{-7}$&$10^{-3}$&$10^{-2}$\\
        18& $0.25$ & $4\cdot10^{-7}$&$10^{-4}$&$10^{-3}$\\   
        19& $0.25$ & $4\cdot10^{-7}$&$10^{-3}$&$10^{-3}$\\    
        20& $0.25$ & $2\cdot10^{-6}$&$10^{-4}$&$10^{-2}$\\
        21& $0.25$ & $2\cdot10^{-6}$&$10^{-3}$&$10^{-2}$\\       
        22& $0.25$ & $2\cdot10^{-6}$&$10^{-4}$&$10^{-3}$\\  
        23& $0.25$ & $2\cdot10^{-6}$&$10^{-3}$&$10^{-3}$\\
    \end{tabular}
    
    \label{app:param_overview_table}
\end{table}

\section{Flux maps at different degrees of inclination}\label{app:inclination_fluxmaps}
\begin{figure*}[h]
    \centering
    % \sidecaption
    \includegraphics[width=0.9 \textwidth]{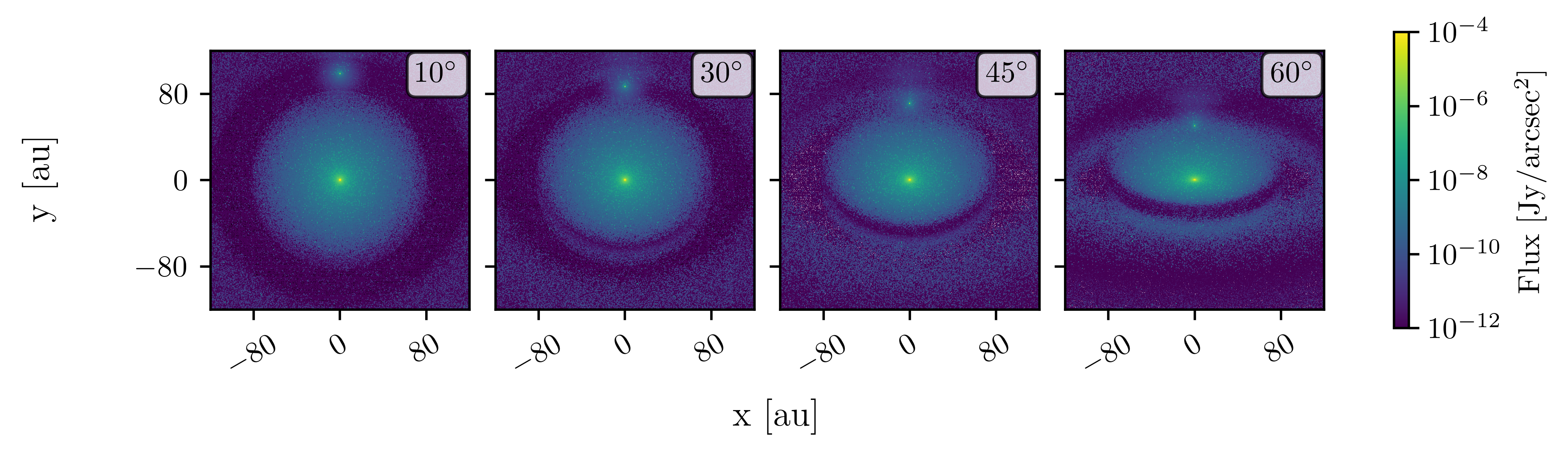}
    \caption{Overview of simulated flux maps at different degrees of inclination (from left to right: 10°, 30°, 45°, and 60°) for the model with \(M_{\rm p } = 1 \,\text{M}_\text{J}, \,\,r_{\rm p } = 100 \,\text{au},\,\,\dot M_{\rm p } = 4\cdot 10^{-7}\, \text{M}_\text{J} \,\,\text{yr}^{-1}, \,\,M_{\text{CPD}} = 10^{-4}\, \text{M}_\text{J}, \,\, \text{and} \,\, M_{\text{CSD}} = 10^{-2} \,\text{M}_\odot\) in the L' band at $3.58 \mu\mathrm{m}$.}
    \label{fig:inclination_fluxmaps}
\end{figure*}
\newpage

\section{Contrast box plots}\label{app:contrast_boxplots}
\begin{figure*}[h]
    \centering
    \sidecaption
    \includegraphics[width=12cm]{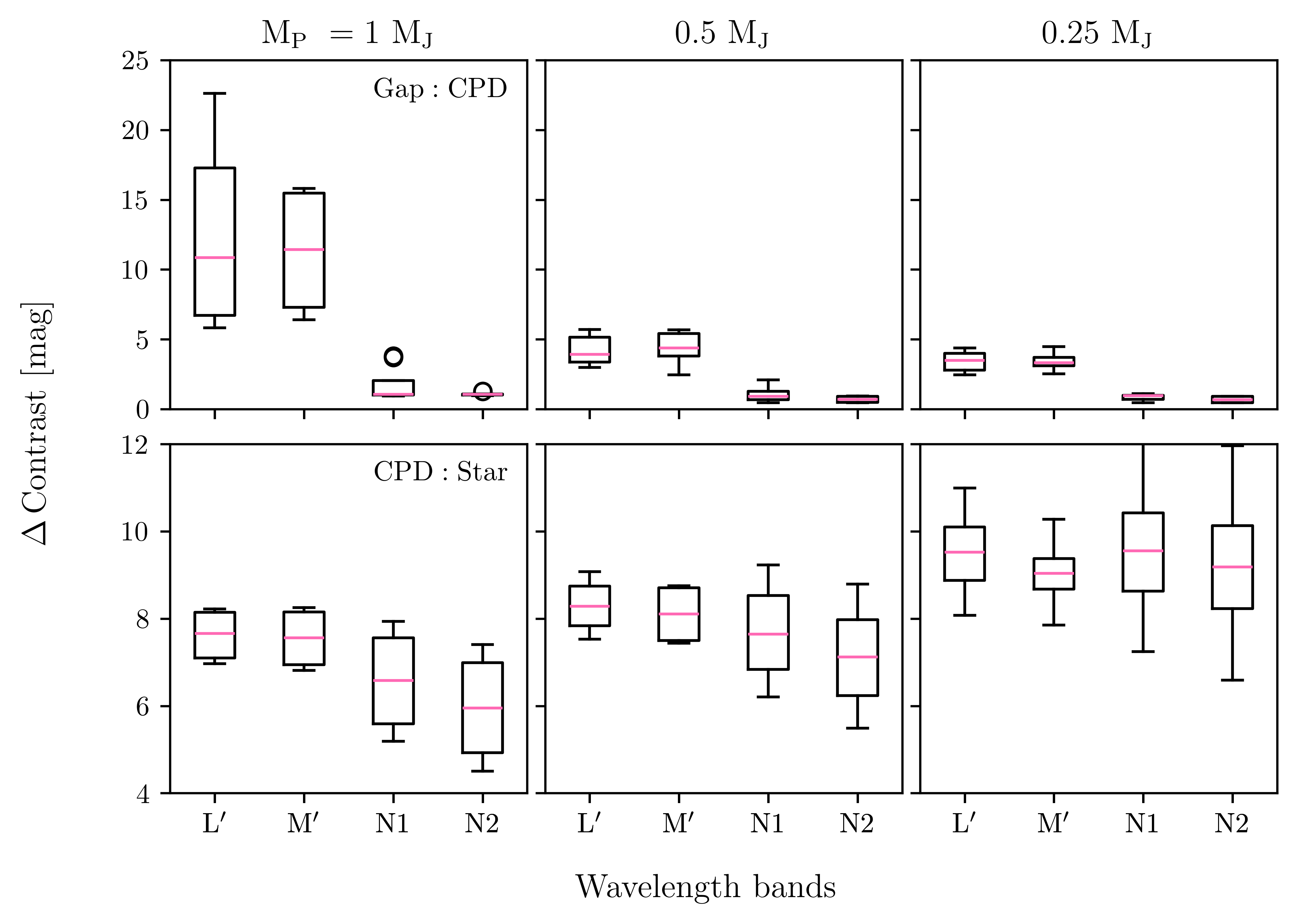}
    \caption{Contrast between the gap and the CPD (top row), and the CPD and the star (bottom row), grouped by planetary mass parameter (from left to right: 1\MJ, 0.5\MJ, and 0.25 \MJ) for all simulations with the planet positioned at 25 au separation.}
    \label{fig:boxplot_M_P_25}
\end{figure*}
\begin{figure*}[h]
    \centering
    \sidecaption
    \includegraphics[width=12cm]{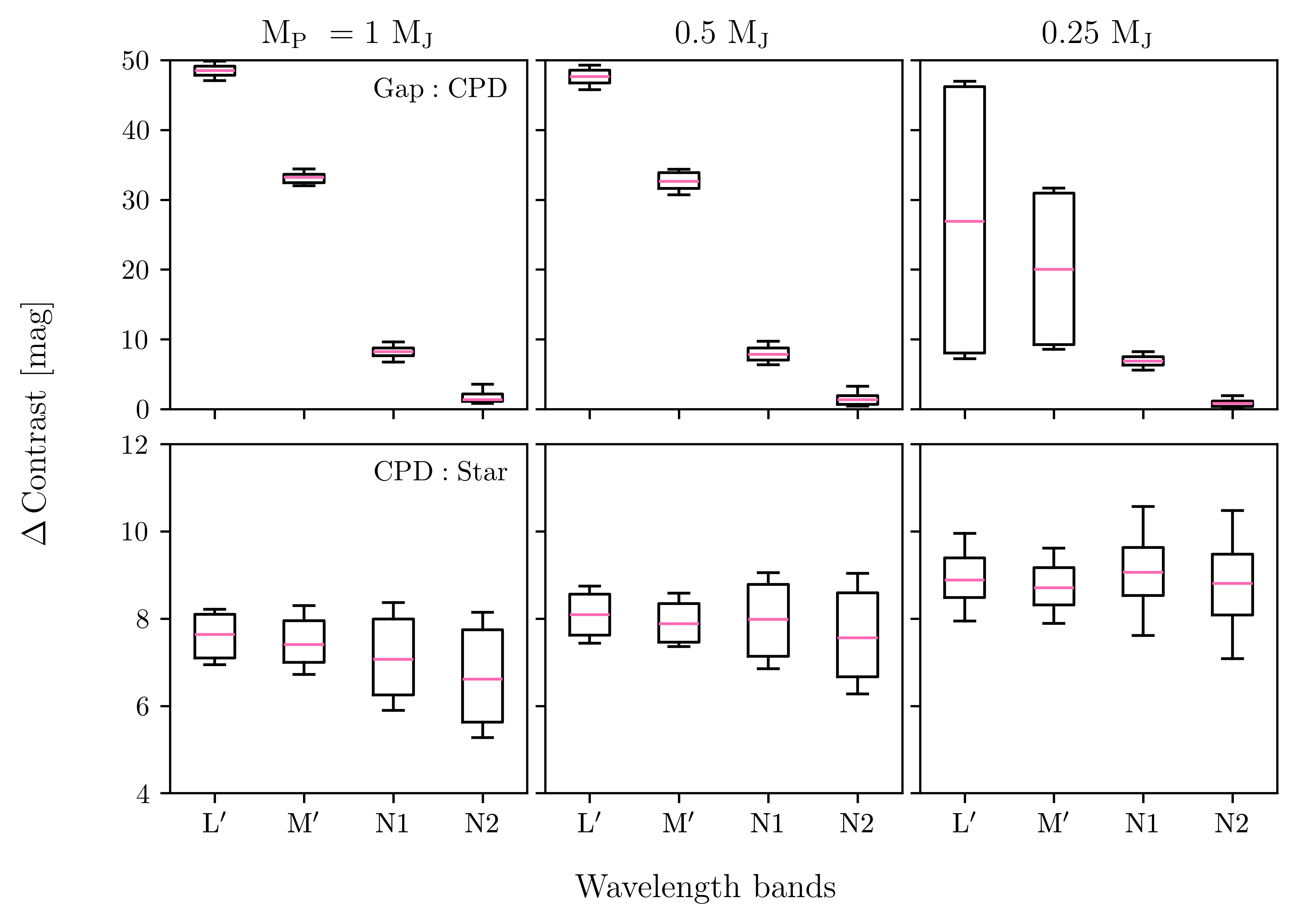}
    \caption{Contrast between the gap and the CPD (top row), and the CPD and the star (bottom row), grouped by planetary mass parameter (from left to right: 1\MJ, 0.5\MJ, and 0.25 \MJ) for all simulations with the planet positioned at 100 au separation. }
    \label{fig:boxplot_M_P_100}
\end{figure*}

\begin{figure*}[h!]
    \centering
    \sidecaption
    \includegraphics[width=12cm]{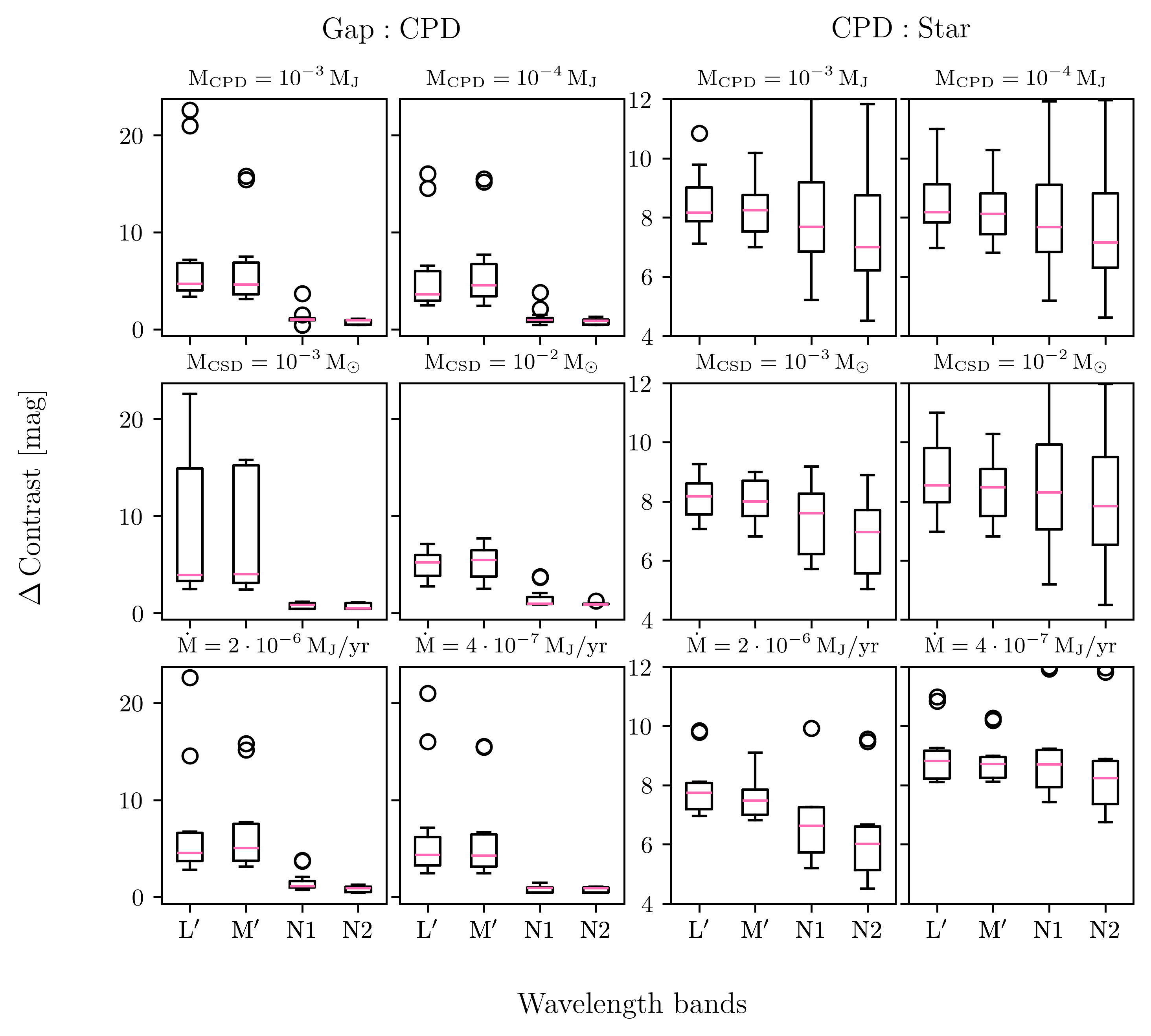}
    \caption{Box plots of the contrast values between the gap and the CPD (left column), and the CPD and the star (right column) for all simulations with the planet positioned at 25 au separation, grouped per row by parameter (from top to bottom: CPD mass, CSD mass, and accretion rate). }
    \label{fig:boxplot_all_25}
\end{figure*}

\begin{figure*}[h!]
    \centering
    \sidecaption
    \includegraphics[width=12cm]{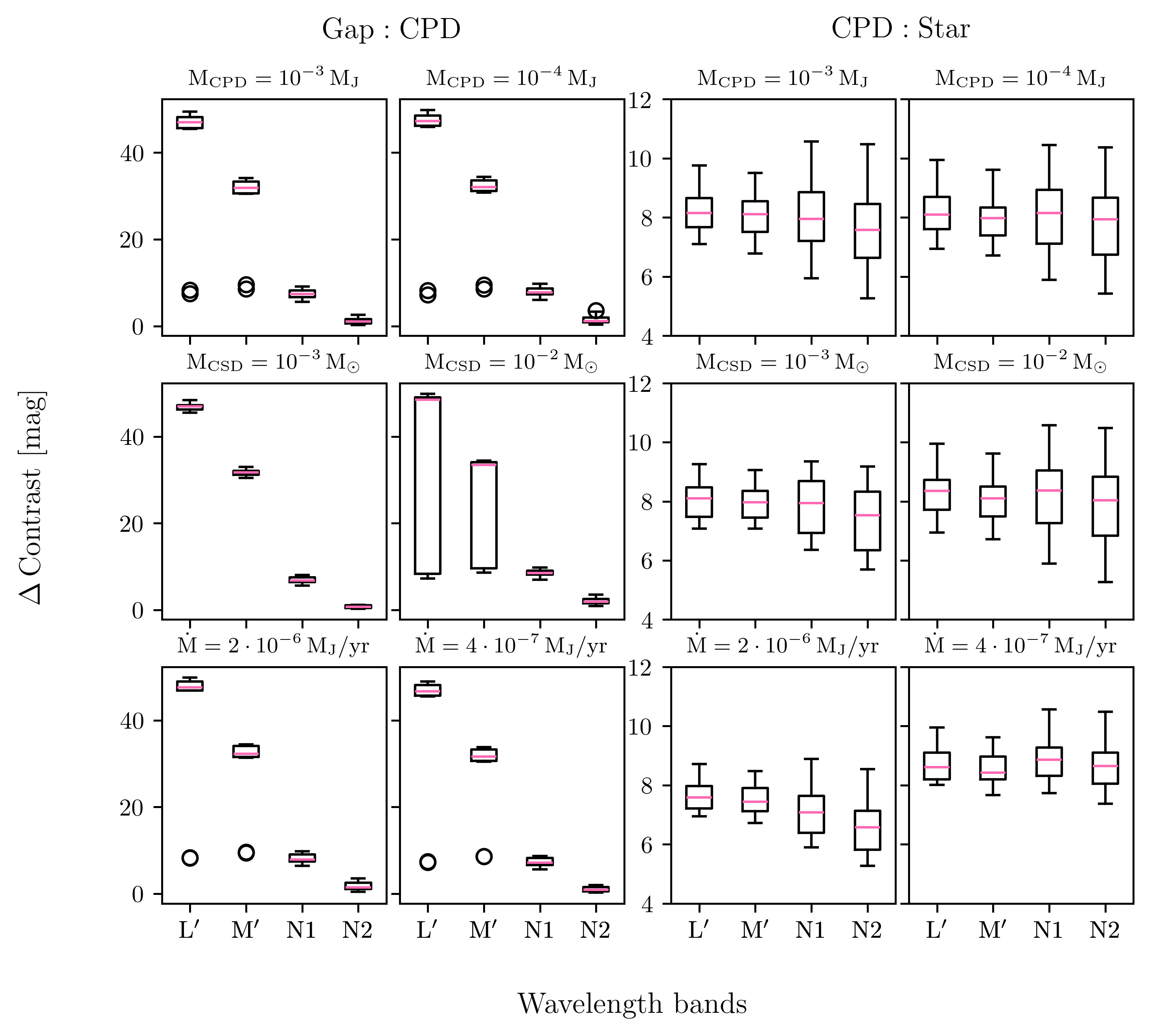}
    \caption{Box plots of the contrast values between the gap and the CPD (left column), and the CPD and the star (right column) for all simulations with the planet positioned at 100 au separation, grouped per row by parameter (from top to bottom: CPD mass, CSD mass, and accretion rate). }
    \label{fig:boxplot_all_100}
\end{figure*}
\clearpage
\newpage

\section{ADI estimated contrasts}\label{app:ADI_contrasts}
\begin{figure*}[h]
    \centering
    \sidecaption
    \includegraphics[width=8cm]{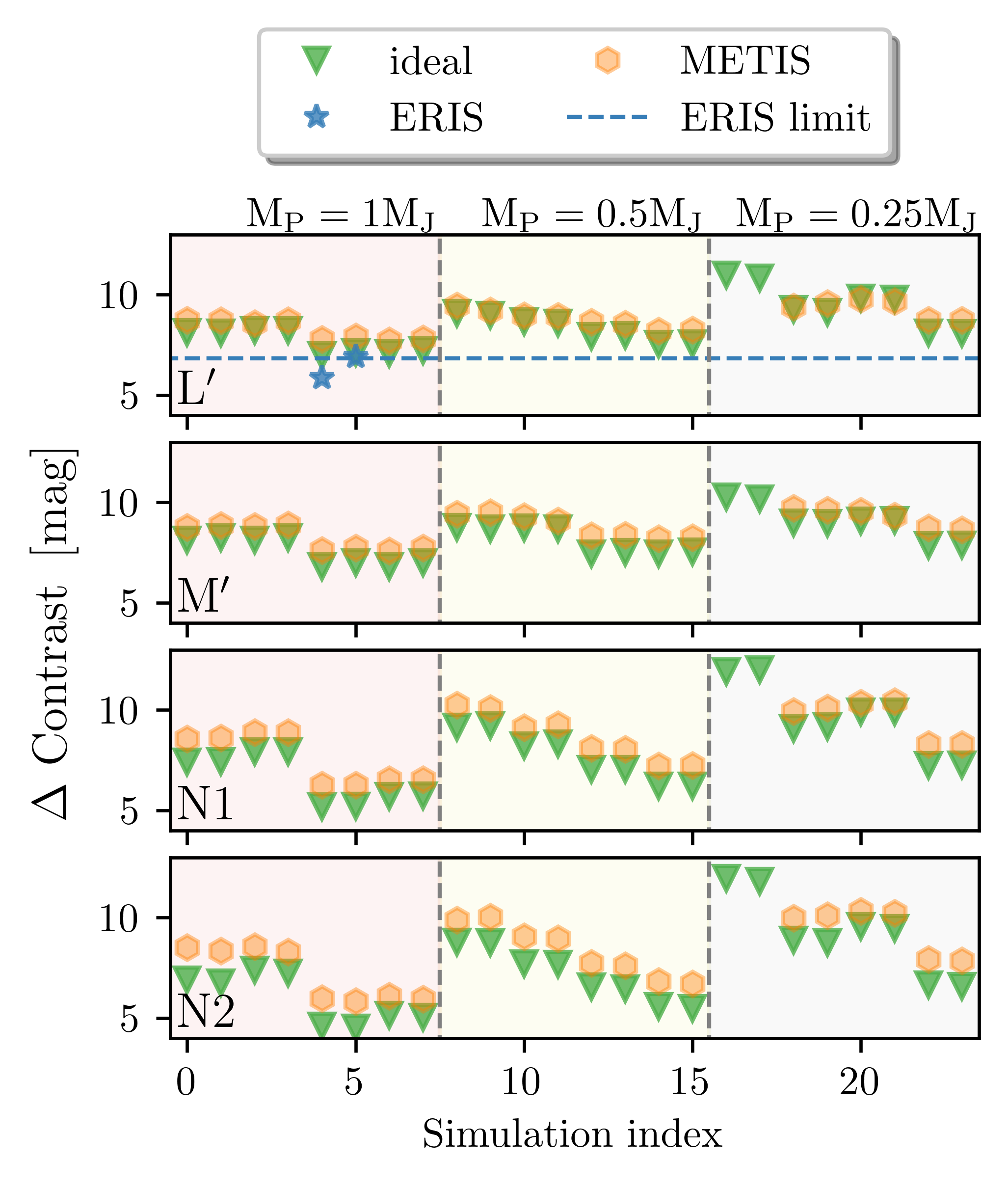}
    \caption{Calculated CPD-to-star contrasts in the 25 au cases, from simulated ERIS (\textit{blue}) and METIS (\textit{orange}) observations, compared to the ERIS detection limit (\textit{dashed blue line}) and the ideal contrasts (\textit{green}). The parameter setup for each simulation is detailed in Appendix~\ref{app:param_overview}.}
    \label{fig:eris_metis_adi_results_25}    
\end{figure*}

\begin{figure*}[h]
    \centering
    \sidecaption
    \includegraphics[width=8cm]{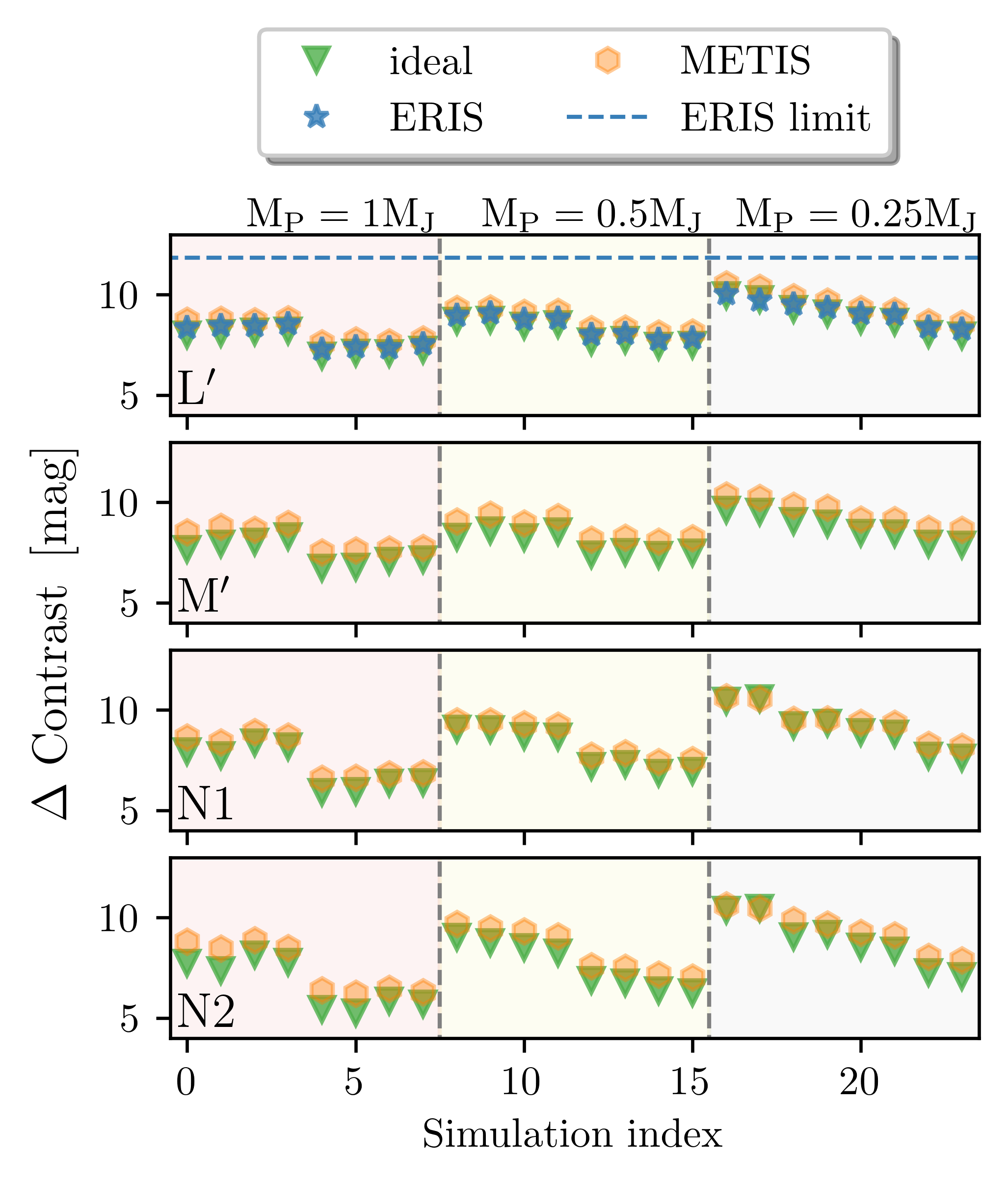}
    \caption{Calculated CPD-to-star contrasts in the 100 au cases, from simulated ERIS (\textit{blue}) and METIS (\textit{orange}) observations, compared to the ERIS detection limit (\textit{dashed blue line}) and the ideal contrasts (\textit{green}). The parameter setup for each simulation is detailed in Appendix~\ref{app:param_overview}.}
    \label{fig:eris_metis_adi_results_100}    
\end{figure*}

\end{appendix}

\end{document}